\documentclass[11pt]{article}
\usepackage{iftex}
\ifXeTeX\else
  \PackageError{manuscript}{Please compile this outline with XeLaTeX}
    {The drafting notes contain Chinese text. Use latexmk -xelatex main.tex.}
\fi
\usepackage{fontspec}
\usepackage{xeCJK}

\IfFontExistsTF{LXGWNeoZhiSong.ttf}{%
  \setCJKmainfont[AutoFakeBold=1.8]{LXGWNeoZhiSong.ttf}%
}{%
  \setCJKmainfont[BoldFont=FandolSong-Bold.otf,
    ItalicFont=FandolKai-Regular.otf]{FandolSong-Regular.otf}%
}
\setCJKsansfont[BoldFont=FandolHei-Bold.otf]{FandolHei-Regular.otf}
\setCJKmonofont{FandolFang-Regular.otf}

\usepackage{setspace}
\usepackage[english]{babel}
\usepackage[a4paper,margin=1in]{geometry}
\usepackage{amsmath,amssymb,amsfonts,amsthm,bm}
\usepackage{graphicx}
\usepackage[export]{adjustbox}
\usepackage{pdflscape}
\usepackage{fancyhdr}
\usepackage[numbers,sort&compress]{natbib}
\usepackage{flafter}
\usepackage{float}
\usepackage{braket}
\usepackage{quantikz}
\usepackage{booktabs,multirow}
\usepackage{caption}
\usepackage{enumitem}
\usepackage{xcolor}
\usepackage{aliascnt}
\usepackage[colorlinks=true,citecolor=blue,urlcolor=blue,
  linkcolor=black]{hyperref}
\usepackage[capitalize]{cleveref}
\usepackage{quantikz}

\graphicspath{{figures/}}

\newtheorem{theorem}{Theorem}[section]
\newaliascnt{lemma}{theorem}
\newtheorem{lemma}[lemma]{Lemma}
\aliascntresetthe{lemma}
\newaliascnt{corollary}{theorem}
\newtheorem{corollary}[corollary]{Corollary}
\aliascntresetthe{corollary}
\newaliascnt{proposition}{theorem}
\newtheorem{proposition}[proposition]{Proposition}
\aliascntresetthe{proposition}
\newaliascnt{remark}{theorem}

\aliascntresetthe{remark}
\newaliascnt{definition}{theorem}

\aliascntresetthe{definition}
\newaliascnt{problem}{theorem}

\aliascntresetthe{problem}
\newaliascnt{assumption}{theorem}

\aliascntresetthe{assumption}
\newaliascnt{result}{theorem}

\aliascntresetthe{result}

\crefname{assumption}{Assumption}{Assumptions}
\crefname{result}{Result}{Results}
\crefname{example}{Example}{Examples}
\crefname{appendix}{Appendix}{Appendices}
\Crefname{appendix}{Appendix}{Appendices}

\definecolor{darkblue}{HTML}{1c4963}

\hypersetup{
  pdftitle={Gate-Efficient Quantum Algorithms for Time-Dependent Dissipative Evolution with Separate Oracle Bounds},
  pdfsubject={Manuscript outline with Chinese drafting notes},
  pdfauthor={}
}

\usepackage{mathtools,tabularx,subcaption,soul}
\usepackage{algorithm,algpseudocode}

\title{An Efficient End-to-End Quantum Algorithm for the Steady Stokes Equations}

\author{
\parbox{0.95\textwidth}{
\centering
Haochen Lyu\textsuperscript{1}\quad
Dong An\textsuperscript{2}\thanks{
\href{mailto:dongan@pku.edu.cn}{dongan@pku.edu.cn}
}\quad
Yong Xu\textsuperscript{1,3}\thanks{
\href{mailto:hsux3@nwpu.edu.cn}{hsux3@nwpu.edu.cn}
}
\\
\vspace{1em}
\small
\textit{\textsuperscript{1}School of Mathematics and Statistics, Northwestern Polytechnical University, Xi'an, China}
\\
\textit{\textsuperscript{2}Beijing International Center for Mathematical Research, Peking University, Beijing, China}
\\
\textit{\textsuperscript{3}MOE Key Laboratory for Complexity Science in Aerospace, Northwestern Polytechnical University, Xi'an, China}
}
}

\date{\today}

\hypersetup{
    pdftitle={An Efficient End-to-End Quantum Algorithm for the Steady Stokes Equations},
    pdfauthor={},
    pdfsubject={Preprint}
}

\begin{document}

\pagenumbering{arabic}
\maketitle


\begin{abstract}

We develop an end-to-end quantum algorithm for solving the
$d$-dimensional steady Stokes equations. Starting from a marker-and-cell
(MAC) discretization, our algorithm constructs efficiently implementable
quantum inputs for the resulting saddle-point system and applies quantum
linear system solver to prepare the solution state, from which physically
relevant quantities can be extracted, completing the computational pipeline
from discretization to observable estimation. We further establish the
end-to-end algorithmic complexity for computing the target physical
observables. In particular, for a given tolerance $\epsilon$, estimating
a regional kinetic energy fraction costs
$\widetilde{O}\left(\epsilon^{-2}\right)$, achieving a polynomial
improvement in accuracy in the unpreconditioned setting over the classical
minimum residual (MINRES) method in dimensions $d\ge 3$.

\end{abstract}


\tableofcontents


\section{Introduction}
\label{sec:introduction}
The steady Stokes equations form one of the fundamental models for
incompressible viscous flow and constitute an important building block
for more general incompressible flow solvers. In terms of the velocity
field $u$ and pressure field $p$, the equations couple a viscous
momentum balance with the incompressibility constraint,
\begin{equation}\label{eqstokes}
    -\Delta u+\nabla p=f,
    \qquad
    \nabla\cdot u=0,
\end{equation}
for a given forcing term $f$. The numerical solution of~\eqref{eqstokes}
is a classical example of a constrained saddle-point
problem~\cite{benzi2005saddle,elman2014finite}. Among the standard
discretizations, the marker-and-cell (MAC)
scheme~\cite{harlow1965mac,stokesmac2order} places the velocity and
pressure unknowns on staggered grids and yields a stable and highly
structured discrete system. The resulting matrix is sparse yet symmetric
indefinite, and contains a pressure nullspace associated with the
invariance of the pressure under addition of a
constant~\cite{benzi2005saddle,elman2014finite}.

For a $d$-dimensional Cartesian grid with uniform mesh size $h$, the MAC
discretization contains
\(
    N_{\mathrm{dof}}
    =
    \Theta(dh^{-d})
\)
degrees of freedom. Hence the cost of explicitly computing or storing
the discrete solution grows rapidly as either the spatial resolution or
the dimension increases. Krylov methods such as
MINRES~\cite{paige1975minres} exploit the sparsity of the saddle-point
matrix and can be accelerated substantially by appropriate Stokes
preconditioners~\cite{elman2014finite}. Nevertheless, their cost retains
at least a linear dependence on $N_{\mathrm{dof}}$, and therefore
inherits the $h^{-d}$ growth of the discretization. The resulting
$h^{-d}$ scaling motivates the investigation of alternative
computational paradigms for high-dimensional instances.

Quantum linear system algorithms offer a promising alternative~\cite{surveyqlsp}. 
Starting with the Harrow–Hassidim–Lloyd (HHL) algorithm~\cite{harrow2009hhl}, it was shown that, under suitable sparsity, conditioning, input-access, and output assumptions, the solution of an $N$-dimensional linear system can be encoded in a quantum state with only polylogarithmic scaling in $N$, potentially yielding an exponential improvement in dimension dependence over classical solvers. 
For PDE discretizations, however, the condition number $\kappa$ typically grows with the mesh resolution, so the suboptimal $\kappa$ and precision ($\epsilon_x$) scalings of early algorithms can quickly erode this advantage. 

Subsequent works have steadily alleviated these bottlenecks. 
For example, methods based on linear combination of unitaries and quantum singular value transformation reduced the precision dependence to polylogarithmic in $1/\epsilon_x$~\cite{childs2017qlsp,gilyen2019qsvt}, while adiabatic, kernel reflection, and variable time amplitude amplification approaches improved the condition number dependence from quadratic to linear~\cite{subasi2019adiabatic,an2022aqc,costa2022optimal,dalzell2024shortcut,low2024quantum}. 
In particular, recent solvers achieve the optimal $\mathcal{O}(\kappa \log(1/\epsilon_x))$ matrix query complexity~\cite{costa2022optimal,dalzell2024shortcut} or the optimal $\mathcal{O}(\kappa)$ state-preparation query complexity~\cite{low2024quantum}, and the remaining gap to simultaneously matching both query complexity lower bounds~\cite{somma2021verification,costa2025lower} has recently been closed~\cite{low2026multivariatequantumsignalprocessing,gao2026simultaneouslyqueryoptimalquantumlinearsystem} using solvers built on the transducer framework~\cite{belovs2024taming}. 
With optimal quantum linear system solvers now available, this work addresses a central question: under what conditions can solving the steady Stokes equations yield a rigorous end-to-end quantum advantage?

\subsection{Main Contributions}
A fundamental challenge in assessing quantum algorithms for PDEs is that
preparing a quantum state proportional to the discrete solution does not
by itself solve the original computational
problem~\cite{montanaro2016fem}. To realize a genuine speedup, the
entire algorithmic pipeline must be carefully coordinated. The linear
system to be solved requires an efficient block encoding of its
coefficient matrix, efficient preparation of its right-hand side as a
quantum state, and a bounded condition number to control the cost of the
quantum linear system problem (QLSP). Crucially, physically meaningful
quantities must ultimately be extracted from the normalized quantum
state~\cite{harrow2009hhl,gilyen2019qsvt,montanaro2016fem}. Full-state
tomography would generally destroy the favorable scaling with the
dimension of the linear system~\cite{haah2017tomography}. Consequently,
a complexity advantage in the QLSP subroutine alone does not establish a
useful quantum advantage for solving PDEs. A meaningful comparison with
a classical solver must account for the entire pipeline, from
discretization to observable estimation~\cite{montanaro2016fem}.

To address the end-to-end challenge, the present work develops a quantum
framework for estimating scalar observables of the $d$-dimensional steady Stokes
equations. Built on the MAC
saddle-point discretization, this work systematically resolves each
bottleneck in the quantum pipeline. 
In particular, we treat pressure nullspace removal, quantum
input preparation, linear system solution, and observable estimation within a unified error and complexity analysis. Under explicit
assumptions on solution regularity, nondegeneracy, and structured data
access, this work establishes the full computational workflow of the quantum solver. The main contributions are summarized as follows.

\begin{enumerate}
    \item \textbf{A quantum-compatible treatment of the pressure nullspace.}
    We show sharp condition number scalings for three MAC
    formulations handling the pressure nullspace: single-point pressure
    pinning, an orthonormal zero-mean pressure basis, and rank-one
    nullspace stabilization. 
    The comparison identifies the conditioning
    penalty incurred by pinning and the basis transformation cost
    inherent in the zero-mean formulation. Building on established
    rank-one regularization, we construct the scaled stabilized system
    \[
        \widetilde K_{h,\gamma}
        = h^2 K_h+\gamma q_0q_0^T,
        \qquad \gamma=\Theta_d(1),
    \]
    where \(q_0\) is the normalized constant-pressure
    mode. The stabilized system is shown to preserve the original
    zero-mean Stokes solution and to have condition number
    \(\Theta_d(h^{-2})\). 

    \item \textbf{Explicit quantum inputs and physically meaningful outputs.}
    We construct the normalized right-hand-side state in the stabilized system and block encodings of the scaled
    stabilized matrix with explicit normalization and
    gate cost bounds. The resulting inputs are combined with a
    transducer-based quantum linear system solver, accounting separately
    for matrix queries and right-hand-side state preparation queries. To obtain classical
    outputs without reconstructing the full velocity and pressure
    fields, we express selected physical quantities as quadratic
    observables and ratios and estimate them via amplitude estimation.

    \item \textbf{End-to-end complexity and output-dependent dimension thresholds.}
    We combine discretization, solution state, and observable estimation errors to estimate the total quantum cost in terms of the target physical accuracy \(\epsilon\). For the nondegenerate regional
    kinetic energy fraction, the unpreconditioned quantum gate
    complexity is
    \[
        \widetilde O_d\!\left(
            \epsilon^{-2}\log\frac{1}{\delta}
        \right),
    \]
    where \(\delta\) is the allowed failure probability. 
    We compare the resulting
    accuracy exponents against classical MINRES under
    different preconditioning scenarios. For the regional kinetic energy
    fraction, the quantum upper bound is strictly smaller than
    the corresponding unpreconditioned MINRES for \(d\ge3\).
    The quantum bound also grows more slowly than the cost of explicitly
    processing the full grid for \(d\ge5\). 
    The
    corresponding sufficient dimensions for the regional
    viscous dissipation fraction, regional pressure gradient fraction,
    dissipation-to-energy ratio, and pressure-gradient-to-viscous-force ratio are \(6\), \(6\), \(7\), and \(8\), respectively. 
    We also compare our quantum cost versus classical costs in the preconditioned setting. 
\end{enumerate}

\subsection{Related Work and Comparison}
Despite the rapid development of quantum linear system algorithms,
their application to incompressible flow problems remains much less
developed. Quantum algorithms have been investigated for several
fluid dynamics formulations~\cite{meng2023hydrodynamic,wang2025qlbm}, but studies directly targeting the
Stokes equations are still less developed. Liu et al.\ proposed a variational quantum linear solver approach for
potential and Stokes flows, in which finite difference and generalized
differential quadrature discretizations are combined with VQLS and
demonstrated on two-dimensional benchmark problems~\cite{liu2024stokesvqls}. The method, however, relies on a hybrid
variational optimization whose overall convergence complexity is not
known in general, and the complexity reported in that work is evaluated
through heuristic scaling. Therefore, although the numerical results
demonstrate the feasibility of the VQLS formulation, they do not establish a rigorous end-to-end quantum advantage. More recently, a Schr\"odingerisation-based approach has been proposed
for Stokes flow using an artificial-compressibility regularization and
explicit quantum circuits~\cite{jin2026schrodingerisation}. These
studies demonstrate that quantum computation can be incorporated into Stokes solvers.
Our work focuses on a different formulation about the steady Stokes equation rather than the Stokes flow. 

Additionally, we focus our comparison on classical algorithms for solving the Stokes saddle-point system. Since this system is symmetric but indefinite, we adopt MINRES, a standard Krylov subspace method for such systems, as the classical baseline. We compare the end-to-end complexity of our quantum algorithm with that of MINRES, accounting for input-state preparation and scalar-output estimation. Table~\ref{tab:intro-comparison} summarizes this comparison and identifies the spatial dimensions in which our algorithm offers an asymptotic advantage over MINRES.
\begin{table}[!htbp]
\centering
\caption{Dimension thresholds for an asymptotic quantum advantage
over MINRES. Each entry specifies the spatial dimensions in which
the quantum end-to-end complexity bound has a strictly smaller
exponent of $1/\epsilon$ than the corresponding MINRES bound,
where $\epsilon$ is the target scalar-output error.
The output quantities are defined in the main text.}
\label{tab:intro-comparison}
\setlength{\tabcolsep}{5pt}
\renewcommand{\arraystretch}{1.15}
\begin{tabularx}{\linewidth}{
  >{\raggedright\arraybackslash}X ccc
}
\toprule
& \multicolumn{3}{c}{Preconditioning} \\
\cmidrule(lr){2-4}
Output quantity
& \shortstack{Neither\\method}
& \shortstack{Both\\methods$^\dagger$}
& \shortstack{MINRES\\only} \\
\midrule
Regional kinetic-energy fraction
& $d\ge3$ & $d\ge3$ & $d\ge5$ \\

Regional viscous-dissipation fraction
& $d\ge4$ & $d\ge4$ & $d\ge6$ \\

Regional pressure-gradient fraction
& $d\ge4$ & $d\ge4$ & $d\ge6$ \\

Dissipation relative to kinetic energy
& $d\ge5$ & $d\ge5$ & $d\ge7$ \\

Pressure-gradient versus viscous-force strength
& $d\ge6$ & $d\ge6$ & $d\ge8$ \\
\bottomrule
\end{tabularx}

\smallskip
\begin{minipage}{\linewidth}
\footnotesize
$^\dagger$The comparison with both methods preconditioned
is conditional on an efficient complete quantum preconditioner.
\end{minipage}
\end{table}

The comparison with both methods preconditioned is conditional on an efficient quantum implementation of the preconditioner. Quantum preconditioning has been studied in earlier work~\cite{clader2013preconditioned,tong2021preconditioning}, which shows that reducing the condition number alone need not reduce the overall quantum cost once implementation overhead is included~\cite{tong2021preconditioning}. For the Stokes system considered here, the total cost must account for the construction and normalization of a block-encoding of the preconditioned matrix, the transformation of the right-hand-side state, and the recovery of the original solution state. 
The corresponding dimension thresholds therefore apply only when these operations can be implemented within the assumed complexity bounds.

\subsection{Organization}
The remainder of this paper is organized as follows.
Section~\ref{sec:stokes-mac} introduces the steady Stokes problem, the
$d$-dimensional MAC discretization, and the classical stability and convergence properties.
Section~\ref{sec:quantum-compatible} constructs a scaled rank-one stabilized MAC system that facilitates efficient quantum block-encoding and proves that it preserves the original zero-mean solution and has condition number $\Theta_d(h^{-2})$.
Section~\ref{sec:quantum-input} constructs the right-hand-side state and the
block encoding of the stabilized matrix.
Section~\ref{sec:qlsp} applies the transducer-based quantum linear system solver and derives its query and gate complexities.
Section~\ref{sec:postprocessing} develops the quantum postprocessing of physical observables.  
Section~\ref{sec:end-to-end} combines the discretization, QLSP, and
postprocessing errors into an end-to-end complexity analysis and compares the resulting scaling with classical MINRES.
Finally, Section~\ref{sec:conclusion} summarizes the results and
discusses their implications for structured saddle-point systems.

\section{The \texorpdfstring{$d$}{d}-Dimensional Steady Stokes Problem and MAC Discretization}
\label{sec:stokes-mac}

In this section, we introduce the $d$-dimensional steady incompressible
Stokes problem and its marker-and-cell (MAC) finite-difference
discretization on a uniform staggered Cartesian grid.
We first specify the continuous problem, the staggered discrete spaces,
and the resulting saddle-point linear system. We then summarize the
classical convergence and stability properties that will be used in the
quantum algorithm.


\subsection{Problem setup and the \texorpdfstring{$d$}{d}-dimensional MAC scheme}
\label{subsec:problem-mac}

We consider the steady incompressible Stokes equations
\begin{equation}
\label{eq:stokes-cont}
\left\{
\begin{aligned}
    -\Delta\bm{u}+\nabla p &= \bm{f},
        && \text{in }\Omega,\\
    \nabla\cdot\bm{u} &=0,
        && \text{in }\Omega,\\
    \bm{u}&=0,
        && \text{on }\partial\Omega,
\end{aligned}
\right.
\end{equation}
where
\( 
    \bm{u}
    =
    \bigl(
        u^{(1)},\ldots,u^{(d)}
    \bigr)^T
\)
is the velocity field, $p$ is the pressure,
\(
    \bm{f}
    =
    \bigl(
        f^{(1)},\ldots,f^{(d)}
    \bigr)^T
\)
is a given external force, and the computational domain is the unit hypercube $\Omega=(0,1)^d\subset\mathbb{R}^d$. 
Since only the pressure gradient enters
\eqref{eq:stokes-cont}, the pressure is determined only up to an
additive constant. We therefore use the zero-mean pressure space 

\begin{equation}
\label{eq:continuous-zero-mean}
    L_0^2(\Omega)
    :=
    \left\{
        q\in L^2(\Omega):
        \int_\Omega q(\bm{x})\,d\bm{x}=0
    \right\}.
\end{equation}

Let $N_x$ be the number of uniform cells in each coordinate direction and
set
\(
    h=1/N_x.
\)
We denote
\(
    \bm{1}:=(1,\ldots,1)^T,
\)
and by $\bm{e}_s$ the $s$-th standard basis vector of $\mathbb{R}^d$.

We discretize the pressure by placing the unknowns at cell centers,
\begin{equation}
\label{eq:pressure-grid}
    \mathcal{P}_h
    :=
    \left\{
        h\left(
            \bm{i}-\frac12\bm{1}
        \right):
        \bm{i}\in\{1,\ldots,N_x\}^d
    \right\},
\end{equation}
thus the number of pressure unknowns is
\begin{equation}
\label{eq:Np}
    N_p=N_x^d.
\end{equation}
For each velocity component $s\in\{1,\ldots,d\}$, we use the
multi-index
\[
    \boldsymbol i=(i_1,\ldots,i_d)\in\mathbb Z^d
\]
to label the Cartesian grid points. The physical degrees of freedom of the $s$-th velocity component are indexed by
\begin{equation}
\label{eq:Is}
    \mathcal I_s
    :=
    \left\{
        \boldsymbol i\in\mathbb Z^d:
        i_s=1,\ldots,N_x-1,\quad
        i_r=1,\ldots,N_x,\ r\neq s
    \right\}.
\end{equation}
The corresponding face-centered physical location is
\begin{equation}
\label{eq:velocity-grid-location}
    x_{\boldsymbol i}^{(s)}
    =
    h\left(
        \boldsymbol i-\frac12\boldsymbol 1+\frac12 e_s
    \right).
\end{equation}
Hence, each velocity component contains $(N_x-1)N_x^{d-1}$ degrees of freedom, and the total number of velocity degrees of freedom is
\begin{equation}
\label{eq:Nu}
    N_u
    =
    d(N_x-1)N_x^{d-1}.
\end{equation}
\begin{figure}[tbp]
    \centering
    \includegraphics[width=\textwidth]{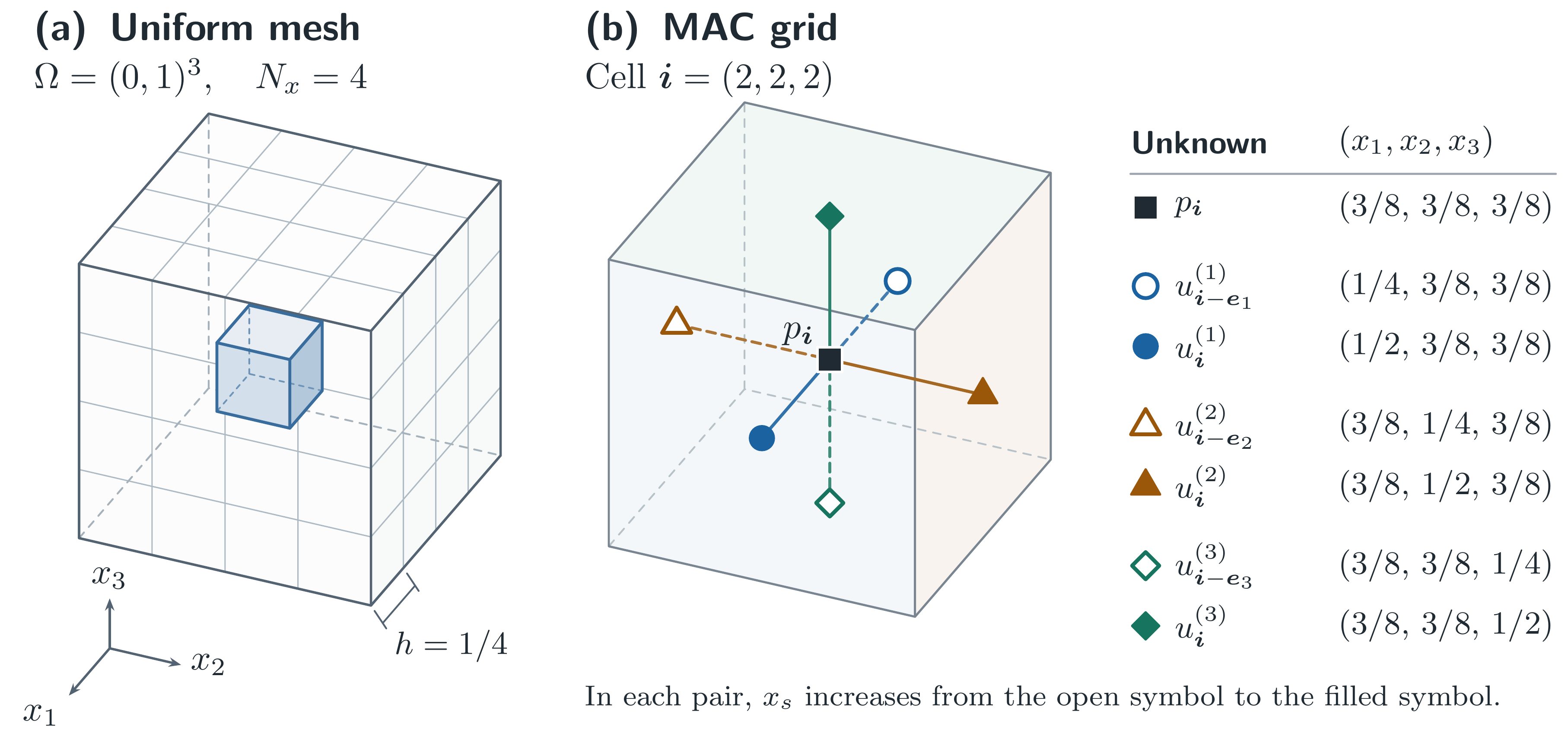}
    \caption{Three-dimensional MAC grid and placement of the discrete
    unknowns. (a) A uniform $4\times4\times4$ partition of the unit cube,
    with an interior cell $\boldsymbol{i}$ of side length $h=1/4$
    highlighted in blue. (b) An enlarged view of the selected cell.
    The pressure $p_{\boldsymbol{i}}$ (filled square) is located at the
    cell center. The velocity components $u^{(1)}$ (blue circles),
    $u^{(2)}$ (ochre triangles), and $u^{(3)}$ (green diamonds)
    are located at face centers: $u^{(s)}_{\boldsymbol{i}-\boldsymbol{e}_s}$ and
    $u^{(s)}_{\boldsymbol{i}}$ lie on the two faces normal to the
    $x_s$ direction, for $s=1,2,3$. Arrows identify the corresponding
    degrees of freedom.}
    \label{fig:mac-grid-3d}
\end{figure}

Following the standard MAC treatment with reflecting boundary
conditions \cite{stokesmac2order}, the normal velocity component is
set to zero on the corresponding physical boundary,
\begin{equation}
\label{eq:normal-bc}
    u_{\bm{i}}^{(s)}=0,
    \qquad i_s=0\ \text{or}\ N_x,
\end{equation}
whereas tangential ghost values are defined by odd reflection. Namely,
for $r\neq s$,
\begin{equation}
\label{eq:reflecting-bc}
    u_{\bm{i}}^{(s)}
    =
    -u_{\bm{i}+\bm{e}_r}^{(s)}
    \quad \text{if } i_r=0,
    \qquad
    u_{\bm{i}}^{(s)}
    =
    -u_{\bm{i}-\bm{e}_r}^{(s)}
    \quad \text{if } i_r=N_x+1.
\end{equation}
We denote the resulting discrete velocity spaces by $V_h^{(s)}$ and set 
\begin{equation}
\label{eq:Vh}
    V_h := \left\{ \bm v_h=(v_h^{(1)},\ldots,v_h^{(d)}) \;\middle|\; v_h^{(s)}\in V_h^{(s)},\ s=1,\ldots,d \right\}. 
\end{equation}
The discrete pressure space is
\begin{equation}
\label{eq:Q0h}
    Q_{0,h}
    :=
    \left\{
        p_h=\{p_{\bm{j}}\}_{\bm{j}\in\mathcal{P}_h}:
        \sum_{\bm{j}}p_{\bm{j}}=0
    \right\}.
\end{equation}
For an appropriate staggered grid function $\phi_h$, define
\begin{equation}
\label{eq:delta-pm}
    \delta_{h,r}^{+}\phi_{\bm{i}}
    :=
    \frac{
        \phi_{\bm{i}+\bm{e}_r}-\phi_{\bm{i}}
    }{h},
    \qquad
    \delta_{h,r}^{-}\phi_{\bm{i}}
    :=
    \frac{
        \phi_{\bm{i}}-\phi_{\bm{i}-\bm{e}_r}
    }{h}.
\end{equation}
The discrete Laplacian is
\begin{equation}
\label{eq:Delta-h}
    \Delta_h
    :=
    \sum_{r=1}^d
    \delta_{h,r}^{+}\delta_{h,r}^{-}.
\end{equation}

The $s$-th momentum equation is discretized at
$\bm{x}_{\bm{i}}^{(s)}$ as
\begin{equation}
\label{eq:mac-momentum}
    -\Delta_hu_{\bm{i}}^{(s)}
    +
    \delta_{h,s}^{+}p_{\bm{i}}
    =
    f_{\bm{i}}^{(s)},
    \qquad
    \bm{i}\in\mathcal I_s,
    \qquad
    s=1,\ldots,d,
\end{equation}
while the incompressibility constraint is imposed at pressure cell
centers:
\begin{equation}
\label{eq:mac-div}
    \sum_{s=1}^d
    \delta_{h,s}^{-}u_{\bm{i}}^{(s)}
    =
    0,
    \qquad
    \bm{i}\in\{1,\ldots,N_x\}^d.
\end{equation}

Collecting all velocity and pressure degrees of freedom into vectors
$\bm{u}\in\mathbb{R}^{N_u}$ and
$\bm{p}\in\mathbb{R}^{N_p}$ , we obtain the saddle-point linear system
\begin{equation}
\label{eq:Kh-system}
    K_h
    \begin{bmatrix}
        \bm{u}\\
        \bm{p}
    \end{bmatrix}
    =
    \begin{bmatrix}
        \bm{f}\\
        \bm{0}
    \end{bmatrix},
    \qquad
    K_h
    :=
    \begin{bmatrix}
        A_h & B_h^T\\
        B_h & 0
    \end{bmatrix}.
\end{equation}
Here $A_h$ is the discrete negative vector Laplacian and we adopt the
sign convention 
\begin{equation}
\label{eq:B-sign}
    B_h=-\operatorname{div}_h,
\qquad
B_h^T=\operatorname{grad}_h.
\end{equation}

We next make the tensor-product structure of the Cartesian MAC discretization explicit. Let
\begin{equation}
\label{eq:Dh}
    D_h
    :=
    \frac1h
    \begin{bmatrix}
        1      &        &        \\
        -1     & 1      &        \\
               &\ddots  &\ddots  \\
               &        &-1      &1\\
               &        &        &-1
    \end{bmatrix}
    \in\mathbb{R}^{N_x\times(N_x-1)}
\end{equation}
denote the one-dimensional staggered difference matrix. With the grid unknowns vectorized in column-major order as in the index oracles, the divergence block associated with the $s$-th velocity component is
\begin{equation}
\label{eq:Bs-tensor}
    B_h^{(s)}
    =
    -
    I_{N_x}^{\otimes(d-s)}
    \otimes D_h
    \otimes
    I_{N_x}^{\otimes(s-1)},
\end{equation}
and therefore
\begin{equation}
\label{eq:Bh-tensor}
    B_h
    =
    \begin{bmatrix}
        B_h^{(1)}&
        \cdots&
        B_h^{(d)}
    \end{bmatrix}.
\end{equation}

For the $s$-th velocity component, the one-dimensional negative second-difference operator in the $x_r$ direction is defined as
\[
    L_r^{(s)}
    =
    \begin{cases}
        \dfrac{1}{h^2}
        \begin{bmatrix}
             2 & -1 &        &        &    \\
            -1 &  2 & -1     &        &    \\
               & \ddots & \ddots & \ddots & \\
               &        & -1 &  2 & -1 \\
               &        &    & -1 &  2
        \end{bmatrix}_{(N-1)\times(N-1)},
        & r=s, \\[12pt]
        \dfrac{1}{h^2}
        \begin{bmatrix}
             3 & -1 &        &        &    \\
            -1 &  2 & -1     &        &    \\
               & \ddots & \ddots & \ddots & \\
               &        & -1 &  2 & -1 \\
               &        &    & -1 &  3
        \end{bmatrix}_{N\times N},
        & r\ne s.
    \end{cases}
\]

In the normal direction $r=s$, homogeneous Dirichlet boundary conditions are imposed. In the tangential directions $r\ne s$, the odd-reflection condition changes the first and last diagonal entries of $L_r^{(s)}$ to $3/h^2$. For example, $v_0=-v_1$ gives
$2v_1-v_0-v_2=3v_1-v_2.$
With the same column-major ordering as in Eq.~\eqref{eq:Bs-tensor}, the velocity block is given by the Kronecker sum
\begin{equation}
\label{eq:As-tensor}
    A_h^{(s)}
    =
    \bigoplus_{r=1}^{d} L_r^{(s)}.
\end{equation}
The full discrete negative vector Laplacian is therefore block diagonal:
\begin{equation}
\label{eq:Ah-block}
    A_h
    =
    \operatorname{diag}
    \bigl(
        A_h^{(1)},\ldots,A_h^{(d)}
    \bigr).
\end{equation}

\subsection{Classical stability and convergence properties}
\label{subsec:mac-properties}
We recall several classical stability and convergence
properties of the MAC discretization that will be
used in the subsequent analysis. Throughout this
subsection, the dimension $d\ge 2$ is fixed, and
all constants are independent of the mesh size $h$
unless otherwise stated.

For a discrete pressure $p_h$ and velocity $\bm v_h$,
we use the norms
\begin{equation}
\label{eq:p-norm}
    \|p_h\|_{0,h}^2
    := h^d\|\bm p\|_2^2,
    \qquad
    \|\bm v_h\|_{0,h}^2
    := h^d\|\bm v\|_2^2.
\end{equation}
The discrete velocity energy norm is defined by
\begin{equation}
\label{eq:u-energy}
    |\bm v_h|_{1,h}^2
    := h^d\bm v^TA_h\bm v.
\end{equation}
The velocity block $A_h$ is symmetric positive definite.
Let
\begin{equation}
\label{eq:e-def}
    e
    :=
    \frac{1}{\sqrt{N_p}}\bm 1_{N_p}
    \in\mathbb R^{N_p}
\end{equation}
denote the normalized constant-pressure vector.
Since the discrete gradient annihilates constants
and the underlying Cartesian grid is connected,
we have
\begin{equation}
\label{eq:kerBT}
    \ker(B_h^T)
    =
    \operatorname{span}\{e\}.
\end{equation}
Consequently, the zero-mean pressure space is
\begin{equation}
\label{eq:Q0-eperp}
    Q_{0,h}
    =
    e^\perp.
\end{equation}

A fundamental stability property of the MAC scheme
is the discrete inf--sup condition. It ensures that
every nonconstant pressure mode is uniformly
controlled by the discrete divergence operator,
thereby excluding spurious pressure modes and
preventing the stability constant from deteriorating
under mesh refinement. The staggered-grid
inf--sup analysis of Shin and
Strikwerda~\cite{shin1997infsup} applies to any
fixed dimension $d\ge 2$ and yields the following
mesh-independent bound.

\begin{lemma}[Discrete MAC inf-sup stability]
\label{thm:mac-infsup}
For any fixed $d \ge 2$, there exists a constant $\beta_d > 0$, independent of $h$, such that
\begin{equation}
\label{eq:mac-infsup}
    \inf_{0 \ne \bm p \in e^\perp} \sup_{0 \ne \bm v \in V_h}
    \frac{h^d \bm p^T B_h \bm v}{|\bm v|_{1,h} \|\bm p\|_{0,h}}
    \ge \beta_d.
\end{equation}
\end{lemma}

The pressure Schur complement is defined by
$S_h := B_h A_h^{-1} B_h^T$.
The discrete inf--sup condition, together with
the mesh-independent continuity of the discrete
divergence, yields uniform spectral bounds on
the zero-mean pressure space.

\begin{corollary}[Schur-complement bounds]
\label{cor:Schur-bounds}
There exist constants $s_{0,d}, s_{1,d} > 0$, independent of $h$, such that
\begin{equation}
\label{eq:Schur-bounds}
    s_{0,d}\|\bm p\|_2^2 \le \bm p^T S_h \bm p \le s_{1,d}\|\bm p\|_2^2,
    \qquad \forall \bm p \in e^\perp.
\end{equation}
In particular, the spectral condition number of the restricted Schur complement is bounded independently of the mesh size $h$:
\[
\kappa(S_h|_{e^\perp})=\mathcal{O}(1).
\]
\end{corollary}

We next recall the second-order convergence
properties of the MAC scheme. Dong, Ying, and
Zhang~\cite{stokesmac2order} established
second-order discrete $\ell^2$ error estimates
for the Stokes equations with reflecting
Dirichlet boundary conditions in two dimensions,
and noted that their analysis can be routinely
extended to three dimensions. The same proof
technique extends to any fixed dimension $d\ge 2$:
the auxiliary-function construction used to
correct the boundary truncation errors is
applied coordinatewise, while the required
discrete inf--sup stability remains valid
in arbitrary fixed dimension. We thus obtain
the following discrete $L^2$ convergence estimates
for the uniform Cartesian MAC grids considered here.

Let $\mathcal I_h^u\bm u$ denote the sampling of
the exact velocity on the staggered velocity grids,
and let $\mathcal I_h^p p$ denote cell-centered
pressure sampling. Define the orthogonal projection
onto the zero-mean pressure space by $\Pi_0:=I_{N_p}-ee^T$
and set $\Pi_h^0p := \Pi_0\mathcal I_h^p p$.
\begin{lemma}[Second-order discrete $L^2$ convergence]
\label{thm:mac-second-order}
Let $\Omega = (0,1)^d$ for a fixed $d \ge 2$. Consider the MAC discretization on a uniform Cartesian grid with homogeneous Dirichlet boundary conditions implemented via odd ghost-cell reflection. If the exact Stokes solution satisfies $\bm u \in W^{4,\infty}(\Omega)^d$ and $p \in W^{3,\infty}(\Omega)$, then the MAC solution $(\bm u_h, \bm p_h) \in V_h \times Q_{0,h}$ satisfies
\begin{align}
    \|\bm u_h - \mathcal{I}_h^u \bm u\|_{0,h} &\le C_d h^2 \left( \|\bm u\|_{4,\infty} + \|p\|_{3,\infty} \right), \label{eq:mac-u-L2}\\
    \|\bm p_h - \Pi_h^0 p\|_{0,h} &\le C_d h^2 \left( \|\bm u\|_{4,\infty} + \|p\|_{3,\infty} \right), \label{eq:mac-p-L2}
\end{align}
where $C_d > 0$ is independent of $h$.
\end{lemma}

\section{Quantum-Compatible Formulation of the Discrete Stokes System}
\label{sec:quantum-compatible}
Although the MAC discretization \eqref{eq:Kh-system} yields a sparse and local linear system, the system is singular because the pressure is determined only up to an additive constant. To make this null space explicit, we introduce the normalized null vector
\begin{equation}
\label{eq:q0}
    q_0 :=
    \begin{bmatrix}
        0\\
        e
    \end{bmatrix}
    \in \mathbb{R}^{N_u+N_p}.
\end{equation}
By \eqref{eq:kerBT}, we have $K_h q_0 = 0$, and hence
$\kappa_2(K_h)=\infty$, where $\kappa_2$ denotes the spectral
condition number. Consequently, the system cannot be used directly in standard linear system algorithms. We therefore consider two standard approaches to remove the pressure-induced null space: single-point pressure pinning and the orthonormal zero-mean formulation.

Restoring nonsingularity is necessary but not sufficient for an efficient linear system solver. The resulting formulation should also retain favorable conditioning, since the complexity of both classical and quantum linear system solvers depends on the condition number. For a quantum algorithm, there is an additional requirement: the matrix and right-hand side must admit efficient quantum access. These considerations lead to different difficulties for the two standard pressure treatments. As shown below, single-point pressure pinning severely deteriorates the condition number, whereas the orthonormal zero-mean formulation preserves favorable conditioning but introduces a basis transformation that is not directly compatible with the local MAC stencil and hence complicates efficient block-encoding.

To overcome these limitations, we instead employ established
rank-one nullspace regularization~\cite{sifuentes2015randomized,
huang2025regularization}, which removes the constant-pressure
null space while simultaneously preserving favorable spectral
properties and enabling an efficient quantum implementation.
As a core theoretical contribution of this work, we rigorously
establish the exact condition-number scalings of all three
formulations (bounds that, to our knowledge, have not been
explicitly proven in the prior literature) and assess their
suitability for efficient quantum input preparation.

\subsection{Rank-one stabilized formulation}
Since the zero-mean and single-point pinning formulations each fail
to meet one of the conditioning and quantum-access requirements
identified above, we defer their detailed constructions and spectral
analyses to Appendices~\ref{app:zero-mean-condition-number} and
\ref{app:single-point-pinning}, respectively.
We proceed directly to the rank-one stabilized formulation, which preserves the original MAC structure while modifying only the constant-pressure mode. Specifically, we introduce the rank-one projector
\begin{equation}
\label{eq:Pe-full}
    P_e
    :=
    q_0q_0^T
    =
    \begin{bmatrix}
        0&0\\
        0&ee^T
    \end{bmatrix},
\end{equation}
and define the stabilized matrix, for $\gamma>0$, as
\begin{equation}
\label{eq:Kgamma}
    K_{h,\gamma}
    :=
    K_h+\gamma P_e
    =
    \begin{bmatrix}
        A_h&B_h^T\\
        B_h&\gamma ee^T
    \end{bmatrix}.
\end{equation}

\begin{theorem}[Rank-one stabilized formulation]
\label{thm:rank-one-system}
Let $\gamma=\Theta_d(1)$. Then $K_{h,\gamma}$ is nonsingular and 
\begin{equation}
\label{eq:Kgamma-kappa}
    \kappa_2(K_{h,\gamma})
    =
    \Theta_d(h^{-2}).
\end{equation}
Moreover, the solution of
\begin{equation}
\label{eq:Kgamma-rhs}
    K_{h,\gamma}
    \begin{bmatrix}
        \bm{u}\\
        \bm{p}
    \end{bmatrix}
    =
    \begin{bmatrix}
        \bm{f}\\
        0
    \end{bmatrix}
\end{equation}
satisfies
\begin{equation}
\label{eq:zero-mean-solution}
    e^T\bm{p}=0
\end{equation}
and coincides exactly with the zero-mean solution of the original MAC
system.
\end{theorem}

\begin{proof}
   We first establish the equivalence with the original MAC system subject
to the zero-mean pressure condition. Premultiplying the stabilized
system by $q_0^T$ and using
$K_hq_0=0$, the symmetry of $K_h$, and
$P_e=q_0q_0^T$ gives
\[
    \gamma e^T\bm p=0.
\]
Since $\gamma\neq0$, it follows that
\[
    e^T\bm p=0.
\]
Consequently, the stabilization term vanishes, and the stabilized
system reduces exactly to the original MAC equations together with
the zero-mean pressure condition. Conversely, any solution of the
original MAC system satisfying $e^T\bm p=0$ is annihilated by $P_e$
and therefore also solves the stabilized system. Hence the two systems are equivalent at the solution level.

Let
\[
    Z\in\mathbb{R}^{N_p\times(N_p-1)}
\]
have orthonormal columns spanning $e^\perp$, and define
\[
    P
    :=
    \begin{bmatrix}
        I_{N_u} & 0\\
        0 & Z
    \end{bmatrix},
    \qquad
    U
    :=
    \begin{bmatrix}
        P & q_0
    \end{bmatrix}.
\]
Since the columns of $P$ form an orthonormal basis for $q_0^\perp$,
the matrix $U$ is orthogonal. Using $K_hq_0=0$ and
$P_e=q_0q_0^T$, we obtain
\begin{equation}
\label{eq:app-rankone-decomposition}
    U^TK_{h,\gamma}U
    =
    \begin{bmatrix}
        \widehat K_{0,h} & 0\\
        0 & \gamma
    \end{bmatrix},
\end{equation}
where
\begin{equation}
\label{eq:app-K0hat-rankone}
    \widehat K_{0,h}
    :=
    P^TK_hP
    =
    \begin{bmatrix}
        A_h & B_h^TZ\\
        Z^TB_h & 0
    \end{bmatrix}.
\end{equation}
Because $U$ is orthogonal, singular values are preserved, and hence
\begin{equation}
\label{eq:app-rankone-spectrum}
    \sigma(K_{h,\gamma})
    =
    \sigma(\widehat K_{0,h})
    \cup
    \{|\gamma|\}.
\end{equation}

The matrix $\widehat K_{0,h}$ is precisely the matrix associated with
the orthonormal zero-mean formulation. Although this formulation is not
used for the quantum input construction, its spectral scaling follows
from the uniform discrete inf-sup condition, the continuity estimate
for the discrete divergence operator, and the standard spectral bounds
for the MAC velocity block:
\begin{equation}
\label{eq:app-K0hat-spectrum-summary}
    \sigma_{\max}(\widehat K_{0,h})
    =
    \Theta_d(h^{-2}),
    \qquad
    \sigma_{\min}(\widehat K_{0,h})
    =
    \Theta_d(1).
\end{equation}
A detailed derivation of these estimates is given in
Appendix~\ref{app:zero-mean-condition-number}.

It follows from \eqref{eq:app-rankone-spectrum} that
\begin{align}
    \sigma_{\max}(K_{h,\gamma})
    &=
    \max\left\{
        \sigma_{\max}(\widehat K_{0,h}),
        |\gamma|
    \right\},
\\
    \sigma_{\min}(K_{h,\gamma})
    &=
    \min\left\{
        \sigma_{\min}(\widehat K_{0,h}),
        |\gamma|
    \right\}.
\end{align}
Therefore, for $\gamma=\Theta_d(1)$,
\[
    \sigma_{\max}(K_{h,\gamma})
    =
    \Theta_d(h^{-2}),
    \qquad
    \sigma_{\min}(K_{h,\gamma})
    =
    \Theta_d(1),
\]
which immediately gives
\[
    \kappa_2(K_{h,\gamma})
    =
    \Theta_d(h^{-2}).
\]
\end{proof}

\subsection{Scaled stabilized system}
For the block-encoding construction, we rescale the sparse MAC part by $h^2$ to avoid an $h^{-2}$ dependence in the block-encoding normalization factor. Since the discrete Laplacian contains coefficients of order $h^{-2}$, this rescaling allows the normalization factor of the sparse component to be chosen independently of $h$.
We therefore define
\begin{equation}
\label{eq:Ktilde}
    \widetilde K_{h,\gamma}
    :=
    h^2K_h+\gamma P_e
\end{equation}
and
\begin{equation}
\label{eq:btilde}
    \widetilde{\bm b}_h
    :=
    h^2
    \begin{bmatrix}
        \bm{f}\\
        \bm{0}
    \end{bmatrix}.
\end{equation}
Here $\widetilde K_{h,\gamma}=h^2K_{h,\gamma/h^2}$, and the
stabilization parameter is applied after scaling the MAC part.
The scaled system has exactly the same physical zero-mean solution as
the original MAC problem. Indeed, for $\gamma\neq0$, the equation
\begin{equation}
\label{eq:scaled-system-equation}
    \widetilde K_{h,\gamma}
    \begin{bmatrix}
        \bm{u}\\
        \bm{p}
    \end{bmatrix}
    =
    h^2
    \begin{bmatrix}
        \bm{f}\\
        \bm{0}
    \end{bmatrix}
\end{equation}
implies $e^T\bm{p}=0$, so that the rank-one stabilization term
vanishes and the original MAC equations are recovered.
\begin{corollary}[Spectral properties of the scaled stabilized system]
\label{cor:Ktilde-kappa}
Let $\gamma=\Theta_d(1)$. Denote by $\sigma_{\max}(\cdot)$ and $\sigma_{\min}(\cdot)$
the largest and smallest singular values, respectively.Then 
\begin{equation}
\label{eq:Ktilde-smax}
    \sigma_{\max}
    \left(
        \widetilde K_{h,\gamma}
    \right)
    =
    \Theta(d), \quad  \sigma_{\min}
    \left(
        \widetilde K_{h,\gamma}
    \right)
    =
    \Theta_d(h^2).
\end{equation}
and the spectral condition number satisfies
\begin{equation}
\label{eq:Ktilde-kappa}
    \kappa_2
    \left(
        \widetilde K_{h,\gamma}
    \right)
    =
    \Theta_d(h^{-2}).
\end{equation}
\end{corollary}
\begin{proof}
According to the proof of Theorem~\ref{thm:rank-one-system}, the constant-pressure mode $q_0$ is orthogonal to the complementary invariant subspace of $K_h$. On this complementary subspace, the extremal singular values satisfy
\[
    \sigma_{\max}
    =
    \Theta(dh^{-2}),
    \qquad
    \sigma_{\min}
    =
    \Theta_d(1).
\]
The rank-one projector $P_e=q_0q_0^T$ acts only on the constant-pressure mode. Therefore, for the scaled matrix in Eq.~\eqref{eq:Ktilde}, its singular values consist of $|\gamma|$ together with $h^2$ times the nonzero singular values of $K_h$. Hence,
\begin{align}
    \sigma_{\max}(\widetilde K_{h,\gamma})
    &=
    \max\!\left\{
        \Theta(d),
        |\gamma|
    \right\}
    =
    \Theta(d),
    \\
    \sigma_{\min}(\widetilde K_{h,\gamma})
    &=
    \min\!\left\{
        \Theta_d(h^2),
        |\gamma|
    \right\}
    =
    \Theta_d(h^2),
\end{align}
where we have used $\gamma=\Theta_d(1)$. Consequently,
\[
    \kappa_2(\widetilde K_{h,\gamma})
    =
    \frac{
        \sigma_{\max}(\widetilde K_{h,\gamma})
    }{
        \sigma_{\min}(\widetilde K_{h,\gamma})
    }
    =
    \Theta_d(h^{-2}),
\]
which completes the proof.
\end{proof}

\section{Quantum Input Preparation}
\label{sec:quantum-input}
In this section, we discuss the quantum input preparation for solving the scaled stabilized MAC system~\eqref{eq:scaled-system-equation} by a quantum linear system algorithm. Specifically, we need to construct two components: a unitary that prepares the normalized right-hand-side state, and a block-encoding of the system matrix. We discuss their constructions separately in the following.

We first introduce the quantum encoding of the velocity degrees of freedom. We index each velocity degree of freedom by a pair $(s,\bm i)$, where $s\in\{1,\ldots,d\}$ denotes the spatial component and $\bm i\in\mathcal I_s$ denotes the corresponding grid coordinates. The total number of velocity degrees of freedom is
\[
N_u=d(N_x-1)N_x^{d-1}.
\]
Under a fixed ordering, we associate these degrees of freedom with the first $N_u$ computational-basis states, denoted by $|s,\bm i\rangle$. We use
$n_f:=\lceil\log_2 N_u\rceil$
qubits for the velocity register, whose dimension is
$M_f:=2^{n_f}$.
Notice that $N_u\le M_f<2N_u$. The remaining $M_f-N_u$ computational-basis states are treated as padding states. Therefore,
\[
M_f=\Theta(dN_x^d).
\]

\subsection{Forcing-state Preparation}
\label{subsec:forcing-state-preparation}

We first construct the quantum state corresponding to the right-hand
side of the scaled MAC system~\eqref{eq:scaled-system-equation}.
Notice that the global mesh factor $h^2$ in the classical right-hand side is canceled after normalization. Therefore, it suffices to prepare the amplitude encoding of the normalized discrete forcing vector $\bm F/\|\bm F\|_2$.

For each velocity degree of freedom $(s,\bm i)$, we evaluate the continuous forcing field at the corresponding face-centered grid point $\bm x_{\bm i}^{(s)}$ and define
\[
F_s^{(\bm i)}
:=
f^{(s)}\bigl(\bm x_{\bm i}^{(s)}\bigr),
\qquad
s=1,\ldots,d,\quad
\bm i\in\mathcal I_s.
\]
For later use in the state preparation procedure, we further define
\begin{equation}
\label{eq:F-global-norm}
    F_{\max}
    :=
    \max_{1\le k\le d} \|f^{(k)}\|_\infty,
    \qquad
    \|\bm F\|_2^2
    :=
    \sum_{s=1}^d \sum_{\bm i\in\mathcal I_s}
    \bigl|F_s^{(\bm i)}\bigr|^2.
\end{equation}
Then the desired right-hand-side state is
\begin{align}
    |b\rangle
    &:=
    \frac{1}{\|\bm F\|_2}
    \sum_{s=1}^d \sum_{\bm i\in\mathcal I_s}
    F_s^{(\bm i)}
    |s,\bm i\rangle
    \label{eq:desired-b-state}
    \\
    &=
    \frac{F_{\max}}{\|\bm F\|_2}
    \sum_{s=1}^d \sum_{\bm i\in\mathcal I_s}
    \frac{F_s^{(\bm i)}}{F_{\max}}
    |s,\bm i\rangle.
    \label{eq:b-state-scaled-form}
\end{align}
Notice that, by the definition of $F_{\max}$, we have
\[
\left|\frac{F_s^{(\bm i)}}{F_{\max}}\right|\le 1
\]
for all valid velocity degrees of freedom. This normalization will allow us to encode the forcing values into amplitudes using controlled rotations.

\subsubsection{Black-Box State Preparation for the Forcing State}

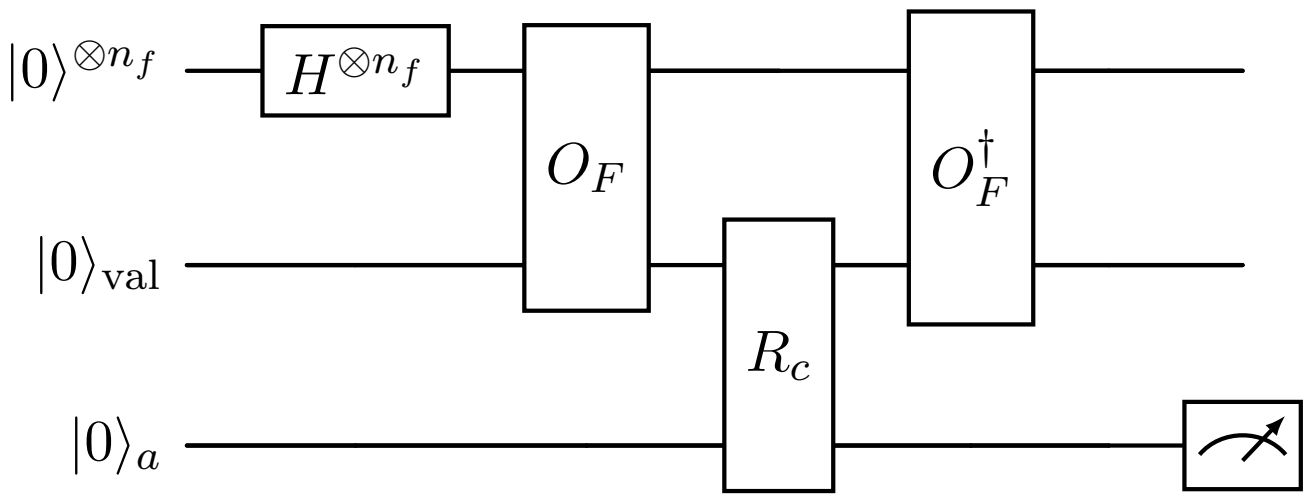
\begin{figure}[t]
\centering
\begin{quantikz}
\lstick{$|0\rangle^{\otimes n_f}$}
& \gate{H^{\otimes n_f}}
& \gate[wires=2]{O_F}
& \qw
& \gate[wires=2]{O_F^\dagger}
& \qw
& \qw
\\
\lstick{$|0\rangle_{\rm val}$}
& \qw
& \qw
& \gate[wires=2]{R_c}
& \qw
& \qw
& \qw \\
\lstick{$|0\rangle_a$}
& \qw
& \qw
& \qw
& \qw
& \qw
& \meter{}
\end{quantikz}
\caption{Black-box loading circuit for the discrete forcing state.}
\label{fig:forcing-state-circuit}
\end{figure}

We now construct the quantum circuit for preparing the forcing state based on the standard black-box state preparation framework introduced by Grover~\cite{grover2000synthesis}. The circuit is shown in Fig.~\ref{fig:forcing-state-circuit}.
Specifically, it coherently loads the sampled forcing values into the amplitudes of the target state, where a single ancilla qubit is used to indicate the successful branch and the auxiliary value register is uncomputed at the end.

The overall state-preparation unitary is given by
\begin{equation}
\label{eq:UF-definition}
    U_F
    :=
    O_F^\dagger R_c O_F H^{\otimes n_f}.
\end{equation}
Here $H^{\otimes n_f}$ prepares the uniform superposition over the $M_f$-dimensional velocity-index register. The reversible oracle $O_F$ provides black-box access to the forcing data and returns zero for the padded indices. Its action is defined as
\begin{equation}
\label{eq:OF-stateprep}
    O_F:
    |s,\bm i\rangle|0\rangle_{\rm val}
    \longmapsto
    |s,\bm i\rangle
    \left|
        \frac{F_s^{(\bm i)}}{F_{\max}}
    \right\rangle_{\rm val}.
\end{equation}
Then, conditioned on the value register, the rotation $R_c$ encodes the queried forcing value, including its sign, into the amplitude of the flag ancilla according to
\begin{equation}
\label{eq:controlled-rotation-F}
    R_c:\quad
    \left|
        \theta
    \right\rangle_{\rm val}
    |0\rangle_a
    \longmapsto\;
    \left|
        \theta
    \right\rangle_{\rm val} \otimes
    \left(
        \theta
        |0\rangle_a
        +
        \sqrt{
            1-
            \theta^2
        }
        |1\rangle_a
    \right),\quad 0\le \theta \leq 1.
\end{equation}
Finally, we apply $O_F^\dagger$ to uncompute the auxiliary value register. Combining the above operations, we have the following result.

\begin{lemma}[Forcing-state loading~\cite{grover2000synthesis}]
\label{lem:forcing-state-loading}
Let $U_F$ be the unitary defined in \eqref{eq:UF-definition}. Then $U_F$ prepares the target discrete forcing state $|b\rangle$ in the $|0\rangle_a$ ancilla branch. Specifically, 
\begin{equation}
\label{eq:UF-action}
    U_F
    \bigl(
        |0\rangle^{\otimes n_f}
        |0\rangle_{\rm val}
        |0\rangle_a
    \bigr)
    =
    \frac{\|\bm F\|_2}{\sqrt{M_f}\,F_{\max}}
    |b\rangle
    |0\rangle_{\rm val}
    |0\rangle_a
    +
    |\Phi^\perp\rangle
    |0\rangle_{\rm val}
    |1\rangle_a.
\end{equation}
Therefore, the success probability of preparing the desired state is $\|\bm F\|_2^2 / (M_f F_{\max}^2)$.Using generalized amplitude amplification, $|b\rangle$ can be prepared with $\mathcal{O}\bigl(\sqrt{M_f}\,F_{\max} / \|\bm F\|_2\bigr)$ queries to $U_F$.
\end{lemma}

\subsubsection{State-Preparation Complexity}
We now analyze the gate complexity for preparing the right-hand-side state~\eqref{eq:b-state-scaled-form}. According to Lemma~\ref{lem:forcing-state-loading}, the success probability of a single application of the state-preparation unitary is determined by the ratio $\|\bm F\|_2/(\sqrt{M_f}F_{\max})$. Using generalized amplitude amplification, we have the following complexity estimate.
\begin{theorem}[Complexity of preparing the Stokes forcing state]
\label{thm:forcing-state-complexity}
Let $T_{O_F}$ denote the quantum gate complexity required to implement the forcing oracle $O_F$. The target discrete forcing state $|b\rangle$ can be prepared using generalized amplitude amplification with total gate complexity
\begin{equation}
\label{stategatecomplexity}
    C_b = \mathcal{O}\left((T_{O_F} + d\log {N_x})\frac{
            \sqrt{dN_x^d}\,
            F_{\max}
        }{
            \|\bm F\|_2
        }
    \right).
\end{equation}
\end{theorem}
\begin{proof}
    According to Lemma~\ref{lem:forcing-state-loading}, generalized amplitude amplification requires
    \[
    \mathcal{O}\left(
        \frac{\sqrt{M_f}\,F_{\max}}
             {\|\bm F\|_2}
    \right)
    \]
    queries to the state-preparation unitary $U_F$ and its inverse $U_F^\dagger$.

    By Eq.~\eqref{eq:UF-definition}, each application of $U_F$ consists of one query to $O_F$, one query to $O_F^\dagger$, one controlled rotation $R_c$, and a layer of $n_f$ Hadamard gates. The controlled rotation $R_c$ can be synthesized using $\mathcal{O}(\operatorname{poly}(n_{\rm val}))$ elementary gates. For a fixed numerical precision $n_{\rm val}$, this cost is $\mathcal{O}(1)$ and does not depend on the grid resolution $N_x$. The Hadamard transform requires $\mathcal{O}(n_f)$ gates. Therefore, the gate complexity of each application of $U_F$ is
    \[
    \mathcal{O}(T_{O_F}+n_f).
    \]
    
    Combining this cost with the number of amplitude amplification steps, we obtain
    \[
    \mathcal{O}\left(
        (T_{O_F}+n_f)
        \frac{\sqrt{M_f}\,F_{\max}}
             {\|\bm F\|_2}
    \right).
    \]
    Finally, using $n_f=\mathcal{O}(d\log N_x)$ and $M_f=\Theta(dN_x^d)$ gives Eq.~\eqref{stategatecomplexity},which completes the proof.
\end{proof}

Notice that the complexity in Eq.~\eqref{stategatecomplexity} contains an explicit factor $\sqrt{N_x^d}$, which appears to increase with the grid resolution. However, for a fixed continuous forcing field, the discrete Euclidean norm $\|\bm F\|_2$ scales with the grid resolution as well and cancels this explicit dependence. We state this observation more precisely in the following result.

\begin{corollary}[Mesh-independent scaling for smooth forcing]
\label{cor:forcing-mesh-independent}
Suppose that the continuous macroscopic forcing field
$\bm f=(f^{(1)},\ldots,f^{(d)})$ is fixed, nonzero, and sufficiently
regular so that its face-centered samples satisfy the discrete
$L^2$ scaling
\begin{equation}
\label{eq:forcing-discrete-L2-scaling}
    h^d\|\bm F\|_2^2
    =
    \Theta_d\!\left(
        \|\bm f\|_{L^2(\Omega)}^2
    \right).
\end{equation}
Then the target forcing state can be prepared deterministically with gate
complexity
\begin{equation}
\label{eq:forcing-state-smooth-complexity}
    \mathcal{O}_d\!\left(
        T_{O_F}+d\log N_x
    \right).
\end{equation}
\end{corollary}

\begin{proof}
According to Eq.~\eqref{eq:forcing-discrete-L2-scaling} and the grid scaling
\[
N_x^d=\Theta_d(h^{-d}),
\]
we have
\[
\|\bm F\|_2
=
\Theta_d\!\left(
    \sqrt{N_x^d}\,
    \|\bm f\|_{L^2(\Omega)}
\right).
\]
Therefore, the amplitude amplification factor in Theorem~\ref{thm:forcing-state-complexity} satisfies
\begin{equation}
\label{eq:forcing-amplification-scaling}
    \frac{\sqrt{dN_x^d}\,F_{\max}}
         {\|\bm F\|_2}
    =
    \mathcal{O}_d\!\left(
        \frac{F_{\max}}
             {\|\bm f\|_{L^2(\Omega)}}
    \right).
\end{equation}
The right-hand side is independent of the grid resolution $N_x$. Hence, for a fixed continuous forcing field, the amplitude amplification overhead is independent of the mesh refinement. Absorbing this factor into the asymptotic notation gives Eq.~\eqref{eq:forcing-state-smooth-complexity}, which completes the proof.
\end{proof}

For smooth macroscopic forcing fields typically considered in physical fluid dynamics, the discrete $L^2$ scaling in Corollary~\ref{cor:forcing-mesh-independent} holds under mesh refinement, and thus the amplitude amplification overhead remains independent of the grid resolution. For source terms that deviate from this setting, such as highly localized singularities, strongly oscillatory fields, or forces that are intrinsically grid-dependent, this scaling may break down. For completeness, in Appendix~\ref{app:alternative-state-preparation}, we further discuss alternative quantum state-preparation strategies for analytically known functions,which may be more efficient in such
cases.

\subsection{Block-encoding of the scaled stabilized system}

 We now discuss the block-encoding of the full scaled stabilized Stokes operator. In addition to the $N_u$ velocity degrees of freedom, we have $N_p$ pressure degrees of freedom, so the total physical dimension is $N_h=N_u+N_p$.
We further pad the system to the next power-of-two dimension
$M=2^{\lceil\log_2 N_h\rceil}$,
and define the extended system matrix and the corresponding padding projector as
\begin{equation}\label{eq:Kext}
    K_{\mathrm{ext}} 
    := 
    \widetilde{K}_{h,\gamma} \oplus I_{M-N_h},
    \qquad
    P_{\mathrm{pad}} 
    := 
    \sum_{j=N_h}^{M-1} |j\rangle\langle j|.
\end{equation}
Because the right-hand side and physical observables vanish on these non-physical indices, the identity block $I_{M-N_h}$ safely preserves the exact physical solution and operator invertibility without altering the global condition number.

To construct a block-encoding of $K_{\mathrm{ext}}$ , we proceed in two steps. We first construct a sparse block-encoding for the principal scaled MAC matrix. Then, we use the linear combination of unitaries (LCU) technique to construct the full stabilized system by incorporating the remaining pressure projector and padding terms.

\subsubsection{Sparse block-encoding of the scaled MAC matrix}
\label{subsec:mac-blockencoding}
Let
\begin{equation}
\label{eq:Kmac-scaled}
    K_h^{\mathrm{MAC}}
    :=
    h^2K_h
\end{equation}
denote the scaled MAC--Stokes matrix. The factor $h^2$ removes the
mesh-dependent $h^{-2}$ scale of the discrete Laplacian without
changing the normalized solution state. 

\begin{figure}[htpb]
\centering
\footnotesize
\begin{quantikz}
    \lstick{$|0\rangle^{\otimes\lceil\log_2s}\rceil$}  
        & \qw
        & \gate{H^{\otimes \lceil\log_2 s}\rceil} 
        & \gate[wires=2]{O_c} 
        & \gate[wires=3]{O_A} 
        & \qw
        & \gate[wires=3]{O_A^\dagger}  
        & \gate[wires=2]{O_r^\dagger} 
        & \gate[wires=2]{\text{SWAP}} 
        & \gate{H^{\otimes \log_2 s}} 
        & \meter{} \\
    \lstick{$|j\rangle$}  
        & \qw
        & \qw 
        & \qw 
        & \qw
        & \qw
        & \qw
        & \qw
        & \qw 
        & \qw 
        & \\
    \lstick{$|0\rangle$}  
        & \qw
        & \qw 
        & \qw 
        & \qw
        & \gate[wires=2]{c\text{-}R}
        & \qw
        & \qw
        & \qw 
        & \qw 
        & \meter{} \\
    \lstick{$|0\rangle$}  
        & \qw
        & \qw 
        & \qw 
        & \qw
        & \qw
        & \qw
        & \qw
        & \qw 
        & \qw 
        & \meter{}
\end{quantikz}
\caption{Quantum circuit for the block-encoding of an $s$-sparse matrix, adapted from the structural framework of Gily\'en et al.~\cite{gilyen2019qsvt}.}
\label{fig:mac-sparse-blockencoding}
\end{figure}
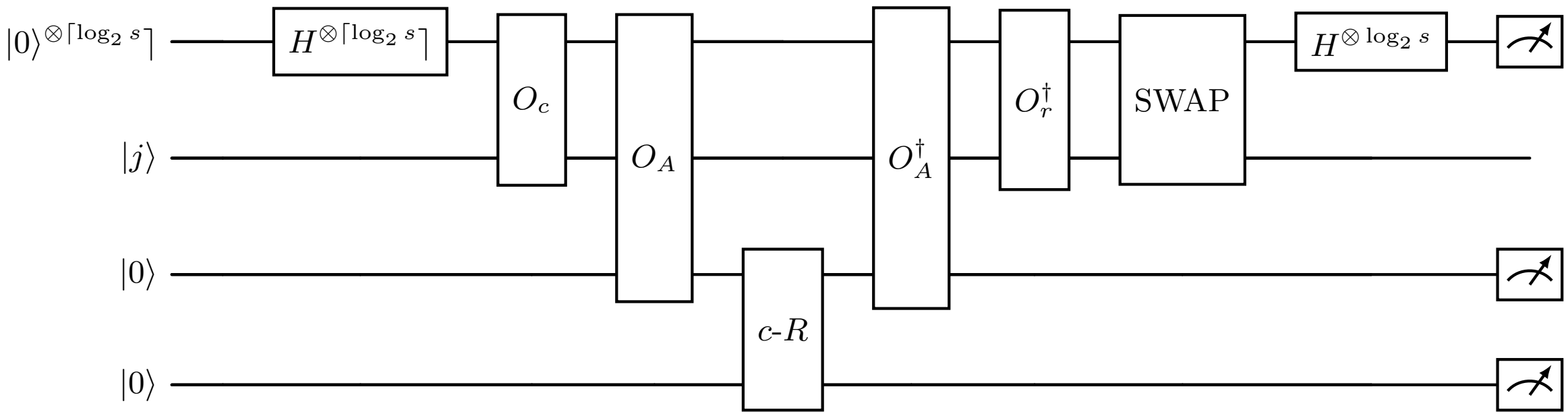

We construct a block-encoding of $K_h^{\mathrm{MAC}}$ using the standard sparse-access framework of Gily\'en et al.~\cite[Lemma~48]{gilyen2019qsvt}. For a general sparse matrix $A$, the required row, column, and value oracles are defined as
\begin{align}
    O_r &: |i\rangle|l\rangle \longmapsto |i\rangle|r(i,l)\rangle, \\
    O_c &: |l\rangle|j\rangle \longmapsto |c(j,l)\rangle|j\rangle, \\
    O_A &: |i\rangle|j\rangle|0\rangle \longmapsto |i\rangle|j\rangle|A_{ij}\rangle, \\
    c\text{-}R &: |\theta\rangle|0\rangle \longmapsto |\theta\rangle \left( \theta|0\rangle + \sqrt{1-|\theta|^2}|1\rangle \right),
\end{align}
where $r(i,l)$ and $c(j,l)$ denote the column and row indices of the $l$-th nonzero element in row $i$ and column $j$, respectively. The corresponding block-encoding circuit is shown in Fig.~\ref{fig:mac-sparse-blockencoding}.

For the scaled MAC matrix, the regular finite-difference stencil allows us to synthesize these oracles explicitly via local quantum arithmetic~\cite{camps2024explicit}, completely bypassing external QRAM. Then, we have the following complexity estimate.
\begin{lemma}[{Complexity of the MAC block-encoding~\cite{gilyen2019qsvt, camps2024explicit}}]
\label{lem:mac-blockencoding-complexity}
The scaled MAC matrix $K_h^{\mathrm{MAC}}$ admits an
$(\alpha_{\mathrm{MAC}}, a_{\mathrm{MAC}}, \epsilon_{\mathrm{MAC}})$
block-encoding $U_{\mathrm{MAC}}$ with normalization factor
\begin{equation}
    \alpha_{\mathrm{MAC}}
    =
    4d(2d+3)
    =
    \mathcal{O}(d^2),
\end{equation}
and gate complexity
\begin{equation}
\label{eq:mac-blockencoding-gate}
    C_{\mathrm{MAC}}
    =
    \widetilde{\mathcal{O}}\!\left(
        d^3\log N_x
    \right).
\end{equation}
\end{lemma}
\begin{proof}
The MAC discretization has a fixed local stencil. Each velocity row
contains one diagonal velocity entry, at most $2d$ nearest-neighbor
velocity entries, and two adjacent pressure entries, whereas each
pressure row contains at most $2d$ adjacent velocity entries.
Therefore,
\begin{equation}
    s_r,s_c\le 2d+3.
\end{equation}
The same bound holds at physical boundaries, since boundary treatment
only modifies existing stencil coefficients and introduces no
additional matrix locations.

We next bound the magnitude of the matrix entries. After multiplication by $h^2$, the discrete Laplacian coefficients become independent of the mesh scale, while the gradient and divergence coefficients have magnitude $O(h)$. For the MAC stencil considered here, including the boundary-modified coefficients, we have
\begin{equation}
    \|K_h^{\mathrm{MAC}}\|_{\max}\le 4d.
\end{equation}
Hence, all entries of the normalized matrix $K_h^{\mathrm{MAC}}/(4d)$ have magnitude at most one.

The sparse-access oracles required by
\cite[Lemma~48]{gilyen2019qsvt} can be implemented directly from the
regular MAC stencil. Given a degree-of-freedom label and a stencil
index, the row and column oracles determine the corresponding
neighbor by reversible coordinate shifts, boundary tests, and
conversion between the MAC multi-index and the global register index.
The value oracle identifies the local stencil type and loads the
corresponding coefficient. These operations require only reversible
integer arithmetic on $O(d)$ coordinates of $O(\log N_x)$ bits and
can be implemented with gate complexity
\begin{equation}
    \widetilde{\mathcal O}(d^3\log N_x),
\end{equation}
including mixed-radix index conversion and finite-precision value
loading.

Applying the sparse-access block-encoding construction to
$K_h^{\mathrm{MAC}}/(4d)$ gives
\begin{equation}
    \alpha_{\mathrm{MAC}}
    =
    4d\sqrt{s_rs_c}
    \le
    4d(2d+3)
    =
    \mathcal O(d^2).
\end{equation}
We pad the row and column stencil lists to length $2d+3$, which gives the normalization factor stated above. Since the construction uses only a constant number of queries to the sparse-access oracles and their inverses, the gate complexity of one application of $U_{\mathrm{MAC}}$ is
\begin{equation}
    C_{\mathrm{MAC}}
    =
    \widetilde{\mathcal O}(d^3\log N_x).
\end{equation}
The finite-precision value loading contributes the block-encoding error $\epsilon_{\mathrm{MAC}}$, which completes the proof.
\end{proof}
\subsubsection{LCU block-encoding of the stabilized system}
\label{subsec:LCU-stabilized}

We now construct a block-encoding of the full stabilized system by combining the scaled MAC operator, the rank-one pressure stabilization, and the identity padding. On the full $M$-dimensional computational space, the extended stabilized matrix can be written as
\begin{equation}
\label{eq:Kext-LCU}
    K_{\mathrm{ext}}
    =
    \bigl(K_h^{\mathrm{MAC}}\oplus 0\bigr)
    +
    \gamma\bigl(P_e\oplus 0\bigr)
    +
    P_{\mathrm{pad}},
\end{equation}
where $P_{\mathrm{pad}}$ is the projector onto the non-physical basis states defined in \eqref{eq:Kext}, and $P_e$ is the stabilization projector defined in \eqref{eq:Pe-full}. We combine block-encodings of these three components using the standard linear combination of unitaries (LCU) construction~\cite[Lemma~52]{gilyen2019qsvt}. Then, we have the following result.

\begin{theorem}[Block-encoding of the stabilized MAC system]
\label{thm:stabilized-blockencoding}
For a fixed stabilization parameter $\gamma>0$, the extended stabilized matrix $K_{\mathrm{ext}}$ admits an $(\alpha_\gamma, a_\gamma, \epsilon_\gamma)$ block-encoding $U_K$ with normalization factor
\begin{equation}
\label{eq:alpha-total}
    \alpha_\gamma
    =
    \mathcal{O}(d^2),
\end{equation}
and gate complexity
\begin{equation}
\label{eq:LCU-cost-corrected}
    C_K
    =
    \widetilde{\mathcal{O}}\!\left(
        d^3\log N_x
    \right).
\end{equation}
\end{theorem}
\begin{proof}
According to Lemma~\ref{lem:mac-blockencoding-complexity}, the principal scaled MAC operator admits a block-encoding with normalization factor
\[
\alpha_{\mathrm{MAC}}=\mathcal{O}(d^2)
\]
and gate complexity
\[
C_{\mathrm{MAC}}
=
\widetilde{\mathcal{O}}(d^3\log N_x).
\]
We next construct normalization-one block-encodings for the remaining
two projectors.

We first consider the rank-one pressure projector $P_e=|q_0\rangle\langle q_0|$. To construct its block-encoding,
 we prepare the uniform superposition
$|q_0\rangle$ over the $N_p$ valid pressure indices. After padding the
register to the next power of two,
$M_p=2^{\lceil\log_2N_p\rceil}$, a constant number of exact
amplitude-amplification rounds suffices because
$N_p/M_p>1/2$. This yields a state-preparation unitary $U_e$ with
gate complexity $\mathcal{O}(\log(N_u+N_p))$. A block-encoding of $P_e$ can then be obtained from the reflection
\[
    R_e
    =
    U_e(2|0\rangle\langle0|-I)U_e^\dagger
\]
and the identity
\[
    P_e=\frac{I+R_e}{2}.
\]
Hence,
\[
    C_{P_e}
    =
    \mathcal{O}(d\log N_x).
\]

We next consider the diagonal padding projector $P_{\mathrm{pad}}$. It admits a
normalization-one block-encoding based on a reversible index comparison
that identifies the padding subspace, with gate complexity
\[
    C_{\mathrm{pad}}
    =
    \mathcal{O}(\log M)
    =
    \mathcal{O}(d\log N_x).
\]

Applying the standard LCU construction~\cite[Lemma~52]{gilyen2019qsvt}
to the three block-encodings in \eqref{eq:Kext-LCU}, the weighted
normalization factors are
$\alpha_{\mathrm{MAC}}$, $\gamma$, and $1$, respectively. Therefore,
\begin{equation}
    \alpha_\gamma
    =
    \alpha_{\mathrm{MAC}}+\gamma+1
    =
    \mathcal{O}(d^2),
\end{equation}
where we have used the fact that $\gamma$ is fixed.

The corresponding SELECT operation invokes the three constituent
block-encodings. Hence, the gate complexity of one application of the full stabilized block-encoding $U_K$ is
\begin{equation}
    C_K
    =
    \mathcal{O}\!\left(
        C_{\mathrm{MAC}}
        +C_{P_e}
        +C_{\mathrm{pad}}
        +C_{\mathrm{sel}}
    \right)
    =
    \widetilde{\mathcal{O}}(d^3\log N_x),
\end{equation}
where the dominant contribution comes from the MAC block-encoding.
Finally, finite-precision errors from the component block-encodings
and the LCU selector are absorbed into the overall error
$\epsilon_\gamma$.
\end{proof}

\section{Transducer-Based Quantum Linear System Solver}
\label{sec:qlsp}

In Section~\ref{sec:quantum-input}, we have constructed a block-encoding $U_A$ of $K_{\mathrm{ext}}/\alpha_\gamma$ and a state-preparation unitary $U_b$ such that
$U_b|0\rangle=|b_h\rangle$,
with costs $C_K$ and $C_b$ for each controlled forward or inverse call, respectively. We now apply the transducer-based quantum linear system solver of \cite[Corollary~6.9]{low2026multivariatequantumsignalprocessing} to the Hermitian system~\eqref{eq:scaled-system-equation}. Then, we have the following result.
\begin{theorem}[{Transducer-based quantum linear-system solver, \cite[Corollary~6.9]{low2026multivariatequantumsignalprocessing}}]
\label{thm:transducer-qlsp}
For any $h$ and $0<\epsilon_x<1/4$, the transducer-based QLSP
applied to~\eqref{eq:scaled-system-equation} prepares a state
$\rho_h$ satisfying
\begin{equation}
\label{eq:transducer-output-guarantee}
\frac12
\left\|
\rho_h-\ket{x_h}\!\bra{x_h}
\right\|_1
\le\epsilon_x,
\end{equation}
with gate complexity
\begin{equation}
\label{eq:transducer-fixed-d-cost}
T_{\mathrm{QLSP}}
=
\mathcal O\left(
\kappa_h C_K\log\frac1{\epsilon_x}
+
\kappa_h C_b
\right).
\end{equation}
The success probability is constant and at least $1/4$.
\end{theorem}
\section{Quantum Post-Processing of the Stokes Solution}
\label{sec:postprocessing}
Conditioned on success, the quantum linear system solver prepares a normalized quantum state
encoding the discrete Stokes solution,
\begin{equation}
\label{eq:solution-state-post}
    |x_h\rangle
    =
    \frac{1}{
        \left\|
        (\bm U,\bm P)^T
        \right\|_2
    }
    \begin{bmatrix}
        \bm U\\
        \bm P
    \end{bmatrix},
\end{equation}
where
    $\bm U
    =( U_1
        \cdots
        U_d)^T$
contains the $d$ staggered velocity components and
$\bm P$ contains the cell-centered pressure degrees of freedom.

The quantum state $|x_h\rangle$ does not directly provide a classical representation of the full velocity and pressure fields. To plot the velocity and pressure fields on the full MAC grid, one
would need to reconstruct their classical values from the solution
state ~\eqref{eq:solution-state-post}, for example using quantum state tomography~\cite{haah2017tomography}, together with the recovery of the overall solution scale.
 A full tomography requires at least $\Omega(N_{\mathrm{dof}})$ repetitions of the quantum algorithm, thus
ruling out an end-to-end cost that is only polylogarithmic in
the grid size, even if the solution state preparation is efficient.

Instead, we focus on physically relevant scalar quantities that can be written as Hermitian quadratic forms
\[
\langle x_h|O|x_h\rangle,
\]
or as ratios of a finite number of such quadratic forms. These quantities can be estimated directly from the quantum solution state without reconstructing the full discrete velocity and pressure fields.
\subsection{Quadratic observables from block-encodings}
\label{subsec:quadratic-observables}
Let $O$ be a Hermitian observable admitting an
$\alpha_O$-normalized block-encoding with per-call gate cost $T_O$.
Expectation values of block-encoded non-unitary operators can be estimated by the Hadamard test, which can further be combined with amplitude estimation~\cite{brassard2002amplitude}, as discussed in Appendix~D and Lemma~35 of~\cite{tong2021preconditioning}. Applying these techniques to the quantum solution state gives the following end-to-end complexity estimates.

\begin{lemma}[{Quadratic-observable estimation~\cite{tong2021preconditioning}}]
\label{lem:quadratic-observable-estimation}
Let $\epsilon_{\mathrm{obs}}>0$ be the target observable error and $\delta\in(0,1)$ be the failure probability. Then, we can estimate
$\langle x_h|O|x_h\rangle$ using the Hadamard test with end-to-end gate complexity
\begin{equation}
\label{eq:observable-total-cost}
    \mathcal{O}\left[
        \frac{\alpha_O^2}
             {\epsilon_{\mathrm{obs}}^2}
        \log\frac1\delta
        \left(
            T_{\mathrm{QLSP}}+T_O
        \right)
    \right].
\end{equation}
When combined with amplitude estimation, the end-to-end gate complexity becomes
\begin{equation}
\label{eq:quadratic-ae-cost}
\widetilde{\mathcal O}\left(
\frac{\alpha_O\log(1/\delta)}
{\epsilon_{\mathrm{obs}}}
(T_{\mathrm{QLSP}}+T_O)
\right).
\end{equation}
\end{lemma}

Since the QLSP prepares a normalized solution state, it is natural to consider physically meaningful ratios of quadratic observables, for which the normalization factors cancel. This obviates the need to recover these factors during post-processing. Individual quadratic quantities can in principle be recovered by multiplying back the normalization factors introduced in the state-preparation and block-encoding procedures, but here we only focus on ratio-type estimators.

Specifically, several physical quantities considered below can be written in the form
\begin{equation}
\label{eq:ratio-general}
    R
    :=
    \frac{a}{b},
    \qquad
    a
    :=
    \langle x_h|O_A|x_h\rangle,
    \qquad
    b
    :=
    \langle x_h|O_B|x_h\rangle
    >0.
\end{equation}
Suppose that $O_A$ and $O_B$ are Hermitian and admit block-encodings with normalization factors $\alpha_A$ and $\alpha_B$, with gate complexities $T_A$ and $T_B$ for each call, respectively. Then, we have the following complexity estimate.
\begin{lemma}[Ratio of quadratic observables]
\label{lem:quadratic-ratio-estimation}
Assume $b\ge b_0$ and $|R|\le\rho$, where $b_0>0$ and $\rho\ge1$ are known bounds. 
Then, for any error $\epsilon_R$ and failure probability $\delta$, 
$R$ can be estimated with end-to-end gate complexity 
\begin{equation}
\label{eq:ratio-total-cost}
\mathcal{O}\left(
\frac{\log(1/\delta)}{b_0^2\epsilon_R^2}
\left[
\alpha_A^2(T_{\mathrm{QLSP}}+T_A)
+
\rho^2\alpha_B^2(T_{\mathrm{QLSP}}+T_B)
\right]
\right).
\end{equation}
When combined with amplitude estimation, the end-to-end
gate complexity becomes
\begin{equation}
\label{eq:coherent-ratio-cost}
\mathcal{\widetilde O}\left(
\frac{\log(1/\delta)}
{b_0\epsilon_R}
\left[
\alpha_A(T_{\mathrm{QLSP}}+T_A)
+
\rho\alpha_B(T_{\mathrm{QLSP}}+T_B)
\right]
\right).
\end{equation}
For fractional observables satisfying $0\le a\le b$,
we may take $\rho=1$.
\end{lemma}

\subsection{Basic post-processing operators}
\label{subsec:post-basic-operators}

In this subsection, we introduce two basic operators that will be used to construct the quadratic observables considered later: the velocity collocation operator and the region selection operator. We explain the motivation for introducing these operators and summarize their block-encoding costs.

\paragraph{Velocity collocation operator.}
We first consider the velocity collocation operator. On a MAC grid, different velocity components are defined on cell faces with different orientations. To evaluate physical quantities such as the kinetic energy, we interpolate the staggered velocity components onto a common cell-centered grid.

Specifically, for the $s$-th velocity component, we use linear interpolation by averaging its values on the two opposite faces of a cell along the $s$-th direction. Let $P_s$ denote the corresponding interpolation operator. On a uniform MAC grid, its action is given by
\begin{equation}
    (P_s U_s)_{\mathbf{i}}
    =
    \frac{1}{2}
    \left(
        U_{s,\mathbf{i}-\mathbf{e}_s}
        +
        U_{s,\mathbf{i}}
    \right).
\end{equation}
We then define the full velocity collocation operator as
\begin{equation}
    P_u
    =
    \operatorname{diag}(P_1,\ldots,P_d),
\end{equation}
so that $P_u U$ gives the cell-centered velocity field.

Using the LCU construction, we have the following block-encoding complexity.

\begin{lemma}[Block-encoding of the velocity collocation operator]
    The velocity collocation operator $P_u$ admits a normalization-one block-encoding requiring a gate complexity of $\widetilde{\mathcal{O}}(d^3 \log N_x)$.
\end{lemma}

\paragraph{Region selection operator.}
We next consider physical quantities restricted to a prescribed region $D\subseteq\Omega$. To evaluate such quantities, we select the contributions from grid points contained in $D$. We define the region selection operator as $M_D = \operatorname{diag}(\mathbf{1}_D)$. 
Instead of fixing the geometry of $D$, we assume access to a quantum oracle $U_D$ that evaluates the indicator function of $D$, defined as
\begin{equation}
    U_D |j\rangle |0\rangle = |j\rangle |\mathbf{1}_D(\mathbf{x}_j)\rangle,
\end{equation}
where $\mathbf{x}_j$ is the coordinate corresponding to the global index $j$. Let $T_D$ denote the gate complexity of one application of $U_D$. Then, we have the following result.

\begin{lemma}[Block-encoding of the region selection operator]
The region selection operator $M_D$ admits a normalization-one
block-encoding using $\mathcal{O}(1)$ queries to $U_D$ and
$\mathcal{O}(1)$ additional primitive quantum gates. Therefore,
its gate complexity is $\mathcal{O}(T_D)$.
\end{lemma}

\subsection{Physical observables and their block-encodings}
\label{subsec:physical-observables}

Estimating physically meaningful ratios of quadratic observables
requires separate estimates of their numerators and denominators.
In this subsection, we present the continuous definitions of
the relevant physical quantities and express their discrete
counterparts as quadratic forms. We then construct block-encodings
of the corresponding Hermitian observable matrices and specify
their normalization factors and per-call gate costs for the
subsequent end-to-end complexity analysis.

\subsubsection{Kinetic energy}
We first consider the kinetic energy in a prescribed region $D\subseteq\Omega$. Per unit fluid density, the continuous kinetic energy is defined as
\[
\frac{1}{2}\int_D |\bm u|^2\,d\bm x.
\]
On the MAC grid, we first apply the velocity collocation operator $P_u$ to interpolate the staggered velocity components $\bm U$ onto the cell centers. We then apply the region selection operator $M_D$ componentwise to select the contributions from the cell centers in $D$. The corresponding discrete regional kinetic energy is
\begin{equation}
\label{eq:regional-kinetic-discrete}
    \frac{h^d}{2}\|M_DP_u\bm U\|_2^2
    =
    \frac{h^d}{2}
    \bm U^T P_u^\dagger M_DP_u\bm U.
\end{equation}

Since the kinetic energy only depends on the velocity variables, we define the corresponding observable on the joint velocity--pressure space as
\begin{equation}
\label{eq:kinetic-observable-region}
    O_{E,D}
    =
    \operatorname{diag}\!\left(
        P_u^\dagger M_DP_u,\,0_p
    \right).
\end{equation}
For the entire domain $D=\Omega$, we have $M_\Omega=I$, and hence
\begin{equation}
\label{eq:kinetic-observable-global}
    O_{E,\Omega}
    =
    \operatorname{diag}\!\left(
        P_u^\dagger P_u,\,0_p
    \right).
\end{equation}
Using the normalized solution state in Eq.~\eqref{eq:solution-state-post}, the discrete regional kinetic energy can be written as
\begin{equation}
\label{eq:kinetic-energy-expectation}
    \frac{h^d}{2}\|M_DP_u\bm U\|_2^2
    =
    \frac{h^d}{2}
    \bigl\|(\bm U,\bm P)^T\bigr\|_2^2
    \langle x_h|O_{E,D}|x_h\rangle.
\end{equation}

We can construct block-encodings of $O_{E,D}$ and $O_{E,\Omega}$ by composing the block-encodings of the corresponding operators using the product construction~\cite[Lemma~53]{gilyen2019qsvt}. This gives the following result.

\begin{lemma}[{Block-encodings of kinetic-energy observables~\cite[Lemma~53]{gilyen2019qsvt}}]
\label{lem:kinetic-energy-block-encoding}
The observables $O_{E,\Omega}$ and $O_{E,D}$ admit block-encodings with $\mathcal{O}(1)$ normalization factors. Their gate complexities are
$\widetilde{\mathcal{O}}(d^3\log N_x)$
and
$\widetilde{\mathcal{O}}(d^3\log N_x+T_D)$,
respectively.
\end{lemma}

\subsubsection{Viscous dissipation}

We next consider the viscous dissipation, which measures the rate at which viscous stresses convert kinetic energy into heat. For unit viscosity, the dissipation in a region $D\subseteq\Omega$ is given by
\begin{equation*}
2\int_D \left\|\frac12\left(\nabla\bm u+\nabla\bm u^T\right)\right\|_F^2\,d\bm x,
\end{equation*}
where \(\frac12\left(\nabla\bm u+\nabla\bm u^T\right)\) is the strain-rate tensor.

To discretize this quantity directly, let $D_s$ denote the standard
discrete derivative in the $s$-th coordinate direction. We scale the derivatives by $h$ to remove the grid-size dependence from the operator normalization. For a collocated velocity field $\bm v$, we define the scaled strain operator $\widetilde G_\varepsilon$ by
\begin{equation}
\label{eq:scaled-strain-operator}
    \begin{aligned}
        (\widetilde G_\varepsilon\bm v)_{ii}
        &=
        \sqrt{2}\,hD_iv_i,
        &&1\le i\le d,
        \\
        (\widetilde G_\varepsilon\bm v)_{ij}
        &=
        hD_jv_i+hD_iv_j,
        &&1\le i<j\le d.
    \end{aligned}
\end{equation}
Applying $\widetilde G_\varepsilon$ to the collocated velocity $P_u\bm U$ gives the scaled strain components, and $M_D$ selects the contributions from the region $D$. Therefore, the discrete viscous dissipation in $D$ is
\begin{equation}
\label{eq:regional-dissipation-discrete}
    h^{d-2}\|M_D\widetilde G_\varepsilon P_u\bm U\|_2^2
    =
    h^{d-2}\bm U^T P_u^\dagger
    \widetilde G_\varepsilon^\dagger M_D
    \widetilde G_\varepsilon P_u\bm U.
\end{equation}
Since the viscous dissipation only depends on the velocity variables, we define the corresponding observable on the joint velocity--pressure space as
\begin{equation}
\label{eq:regional-dissipation-observable}
    O_{\varepsilon,D}
    =
    \operatorname{diag}\!\left(
        P_u^\dagger\widetilde G_\varepsilon^\dagger
        M_D\widetilde G_\varepsilon P_u,\,0_p
    \right).
\end{equation}
Using the normalized solution state $|x_h\rangle$, we have
\begin{equation}
    h^{d-2}\|M_D\widetilde G_\varepsilon P_u\bm U\|_2^2
    =
    h^{d-2}
    \bigl\|(\bm U,\bm P)^T\bigr\|_2^2
    \langle x_h|O_{\varepsilon,D}|x_h\rangle.
\end{equation}
For $D=\Omega$, we have $M_\Omega=I$, which gives the total viscous dissipation on the grid.

Because each scaled directional difference operator has
$\mathcal{O}(1)$ norm, we have
\(
    \|\widetilde G_\varepsilon\|
    =
    \mathcal{O}(\sqrt d).
\)
Therefore, we can construct a block-encoding of $\widetilde G_\varepsilon$ with this normalization
factor $\mathcal{O}(\sqrt d)$ from the directional difference operators. Combining this block-encoding with the normalization-one block-encodings of $P_u$ and $M_D$ using the product construction~\cite[Lemma~53]{gilyen2019qsvt} gives an $\mathcal{O}(d)$ normalization factor for the quadratic dissipation observables. Hence, we have the following result.

\begin{lemma}[Block-encodings of viscous-dissipation observables]
\label{lem:regional-dissipation-block-encoding}
The observables $O_{\varepsilon,\Omega}$ and
$O_{\varepsilon,D}$ admit block-encodings with normalization factors
$\mathcal O(d)$. Their gate complexities are
\[
\widetilde{\mathcal O}(d^3\log N_x)
\quad\text{and}\quad
\widetilde{\mathcal O}(d^3\log N_x+T_D),
\]
respectively.
\end{lemma}

\subsubsection{Viscous-force strength}

We next consider the strength of viscous force. In the  Stokes equations~\eqref{eq:stokes-cont}, the term $-\Delta\bm u$ represents the viscous force driving momentum diffusion. We quantify its global magnitude via the squared $L^2$ norm
    $\|-\Delta\bm u\|_{L^2(\Omega)}^2$.
Let 
$\widetilde L_{\mathrm{MAC}}=h^2(-\Delta_h)$ denote the scaled MAC Laplacian. Then, the corresponding  discrete viscous-force strength is
    $
    h^{d-4}
    \bm U^T
    \widetilde L_{\mathrm{MAC}}^\dagger
    \widetilde L_{\mathrm{MAC}}
    \bm U$.
    
Since this operator only acts on the velocity variables, we define the corresponding observable on the joint velocity--pressure space as
\begin{equation}
\label{eq:viscous-force-observable}
    O_{\Delta,\Omega}
    =
    \operatorname{diag}\!\left(
        \widetilde L_{\mathrm{MAC}}^\dagger
        \widetilde L_{\mathrm{MAC}},\,0_p
    \right),
\end{equation}
Using the normalized solution state, we have
\begin{equation}
    h^{d-4}
    \bigl\|
        \widetilde L_{\mathrm{MAC}}\bm U
    \bigr\|_2^2
    =
    h^{d-4}
    \bigl\|(\bm U,\bm P)^T\bigr\|_2^2
    \langle x_h|O_{\Delta,\Omega}|x_h\rangle.
\end{equation}

Following the same argument as above, we obtain the following block-encoding result.
\begin{lemma}[Block-encoding of the viscous-force observable]
\label{lem:viscous-force-block-encoding}
The observable $O_{\Delta,\Omega}$ admits a block-encoding with
normalization factor $\mathcal O(d^2)$ and gate complexity
\[
\widetilde{\mathcal O}(d^3\log N_x).
\]
\end{lemma}

\subsubsection{Pressure-gradient strength}
We finally consider the pressure-gradient strength. 
In the Stokes momentum equation~\eqref{eq:stokes-cont}, the pressure enters exclusively through its gradient. Since the pressure is defined up to an additive constant while $\nabla p$ is invariant under the transformation $p\mapsto p+C$, we characterize the pressure-gradient strength in a region $D\subseteq\Omega$ by the squared $L^2$ norm
\[
\|\nabla p\|_{L^2(D)}^2.
\]

Let 
$\widetilde G_p=hG_p$ denote the scaled discrete pressure-gradient operator, where the factor $h$ removes the $h^{-1}$ scaling of the discrete derivative. Applying $\widetilde G_p$ to $\bm P$ and restricting the resulting gradient components to $D$ gives the discrete pressure-gradient strength
\begin{equation}
\label{eq:regional-pressure-gradient-discrete}
    h^{d-2}
    \bigl\|M_D\widetilde G_p\bm P\bigr\|_2^2
    =
    h^{d-2}
    \bm P^T
    \widetilde G_p^\dagger
    M_D
    \widetilde G_p
    \bm P.
\end{equation}
Because this quantity only depends on the pressure variables, we define the corresponding observable on the joint velocity--pressure space as
\begin{equation}
\label{eq:regional-pressure-gradient-observable}
    O_{p,D}
    =
    \operatorname{diag}\!\left(
        0_u,\,
        \widetilde G_p^\dagger
        M_D
        \widetilde G_p
    \right).
\end{equation}
Using the normalized solution state, we have
\begin{equation}
    h^{d-2}
    \bigl\|M_D\widetilde G_p\bm P\bigr\|_2^2
    =
    h^{d-2}
    \bigl\|(\bm U,\bm P)^T\bigr\|_2^2
    \langle x_h|O_{p,D}|x_h\rangle.
\end{equation}
For $D=\Omega$, we have $M_\Omega=I$, which gives the global pressure-gradient observable $O_{p,\Omega}$ and the corresponding discrete pressure-gradient strength.

Similarly, we obtain the following block-encoding result.
\begin{lemma}[Block-encodings of pressure-gradient observables]
\label{lem:pressure-gradient-block-encoding}
The observables $O_{p,\Omega}$ and $O_{p,D}$ admit block-encodings with normalization factors $\mathcal O(d)$. Their gate complexities are
\[
\widetilde{\mathcal O}(d^3\log N_x)
\quad\text{and}\quad
\widetilde{\mathcal O}(d^3\log N_x+T_D),
\]
respectively.
\end{lemma}

\subsection{Physical statistics and end-to-end computational complexity}
\label{subsec:physical-ratio-statistics}

\label{subsec:postprocessing-complexity}

As discussed in Subsection~\ref{subsec:quadratic-observables}, we focus on estimating physically meaningful ratios of quadratic observables without recovering the full solution norm. In this subsection, we introduce the physical statistics considered in this work and derive their end-to-end complexities.

Throughout this subsection, we use the shorthand $\langle O\rangle=\langle x_h|O|x_h\rangle$ to denote the expectation value with respect to the normalized solution state.

\subsubsection{Physical statistics}
We consider five key physical statistics, including three regional fractions characterizing spatial distributions and two global ratios comparing different physical quantities.

\paragraph{Regional kinetic-energy fraction.}
We first consider the fraction of the total kinetic energy contained in a prescribed region $D\subseteq\Omega$, defined as
\begin{equation}
\label{eq:etaE}
    \eta_E(D)
    :=
    \frac{\frac12\int_D|\bm u|^2\,d\bm x}{\frac12\int_{\Omega}|\bm u|^2\,d\bm x}.
\end{equation}
Using the kinetic-energy observables introduced in Subsection~\ref{subsec:physical-observables}, its discrete approximation on the MAC grid is
     \[\frac{\langle O_{E,D}\rangle}
             {\langle O_{E,\Omega}\rangle}.\]

\paragraph{Regional viscous-dissipation fraction.}
We next consider the fraction of the total viscous dissipation occurring in $D$. We use the same strain-based definition for the regional and global dissipation and define
\begin{equation}
\label{eq:etaepsilon}
    \eta_\varepsilon(D)
    :=
    \frac{\int_D \left\|\left(\nabla\bm u+\nabla\bm u^T\right)\right\|_F^2\,d\bm x}
         {\int_{\Omega} \left\|\left(\nabla\bm u+\nabla\bm u^T\right)\right\|_F^2\,d\bm x}.
\end{equation}
Using the same discrete strain operator in the numerator and denominator, its discrete approximation is
\[\frac{\langle O_{\varepsilon,D}\rangle}
       {\langle O_{\varepsilon,\Omega}\rangle}.\]
\paragraph{Regional pressure-gradient fraction.}
Similarly, we define the fraction of the total pressure-gradient strength contained in $D$ as
\begin{equation}
\label{eq:etap}
    \eta_{\nabla p}(D)
    :=
    \frac{\|\nabla p\|_{L^2(D)}^2}
         {\|\nabla p\|_{L^2(\Omega)}^2}.
\end{equation}
Its discrete approximation is
\[
\frac{\langle O_{p,D}\rangle}
     {\langle O_{p,\Omega}\rangle}.
\]

\paragraph{Dissipation relative to kinetic energy.}
We also consider the ratio between the total viscous dissipation and the total kinetic energy, which characterizes the strength of the velocity gradients relative to the overall velocity magnitude. We define
\begin{equation}
\label{eq:chi-h}
    \chi_{\varepsilon}
    :=
    \frac{2\int_{\Omega}
        \left\|
            \frac12\left(\nabla\bm u+\nabla\bm u^T\right)
        \right\|_F^2
        \,d\bm x}
         {\frac12\int_{\Omega}|\bm u|^2\,d\bm x}.
\end{equation}
According to the discrete dissipation and kinetic-energy observables, we approximate this ratio on the MAC grid by
\[
\frac{2}{h^2}
\frac{\langle O_{\varepsilon,\Omega}\rangle}
     {\langle O_{E,\Omega}\rangle}.
\]

\paragraph{Pressure-gradient versus viscous-force strength.}
Finally, we consider the ratio between the global pressure-gradient strength and the global viscous-force strength appearing in the Stokes momentum equation:
\begin{equation}
\label{eq:Rpv-h}
    R_{pv}
    :=
    \frac{\|\nabla p\|_{L^2(\Omega)}^2}
         {\|-\Delta\bm u\|_{L^2(\Omega)}^2}.
\end{equation}
Using the corresponding global observables, its discrete approximation is
\[
h^2
\frac{\langle O_{p,\Omega}\rangle}
     {\langle O_{\Delta,\Omega}\rangle}.
\]

\subsubsection{End-to-end estimation complexities}
We now derive the end-to-end complexities for estimating the physical statistics defined above. According to Lemma~\ref{lem:quadratic-ratio-estimation}, the complexity depends on lower bounds for the denominator expectation values and upper bounds for the corresponding ratios.

We assume the following lower bounds:
\begin{equation}
\label{eq:denominator-lower-bounds}
\begin{aligned}
    \langle O_{E,\Omega}\rangle
    &\ge b_{E,0},
    &
    \langle O_{\varepsilon,\Omega}\rangle
    &\ge b_{\varepsilon,0}h^2,
    \\
    \langle O_{p,\Omega}\rangle
    &\ge b_{p,0}h^2,
    &
    \langle O_{\Delta,\Omega}\rangle
    &\ge b_{\Delta,0}h^4,
\end{aligned}
\end{equation}
where
$b_{E,0},b_{\varepsilon,0},b_{p,0},b_{\Delta,0}>0$
are constants independent of the grid size. For the two global ratios, we further assume known mesh-independent upper bounds
\begin{equation}
\label{eq:global-ratio-upper-bounds}
    \chi_{\varepsilon}\le \chi_{\max},
    \qquad
    R_{pv}\le R_{\max},
\end{equation}
where $\chi_{\max},R_{\max}\ge1$. Then, we have the following complexity estimates.
\begin{theorem}[End-to-end estimation complexities]
\label{thm:physical-statistics-complexity}
For any
$\epsilon_{\mathrm{post}},\delta\in(0,1)$,
the statistics defined in
\eqref{eq:etaE}, \eqref{eq:etaepsilon}, \eqref{eq:etap},
\eqref{eq:chi-h}, and \eqref{eq:Rpv-h}
can each be estimated to additive error $\epsilon_{\mathrm{post}}$
with probability at least $1-\delta$ using amplitude estimation,
with respective gate complexities
\begin{align}
    &
    \widetilde{\mathcal O}\!\left(
        \frac{\log(1/\delta)}
             {b_{E,0}\epsilon_{\mathrm{post}}}
        \bigl(T_{\mathrm{QLSP}}+d^3\log N_x+T_D\bigr)
    \right),
    \label{eq:T-etaE}
    \\
    &
    \widetilde{\mathcal O}\!\left(
        \frac{d\log(1/\delta)}
             {b_{\varepsilon,0}\epsilon_{\mathrm{post}}h^2}
        \bigl(T_{\mathrm{QLSP}}+d^3\log N_x+T_D\bigr)
    \right),
    \label{eq:T-etaepsilon}
    \\
    &
    \widetilde{\mathcal O}\!\left(
        \frac{d\log(1/\delta)}
             {b_{p,0}\epsilon_{\mathrm{post}}h^2}
        \bigl(T_{\mathrm{QLSP}}+d^3\log N_x+T_D\bigr)
    \right),
    \label{eq:T-etap}
    \\
    &
    \widetilde{\mathcal O}\!\left(
        \frac{\log(1/\delta)}
             {b_{E,0}\epsilon_{\mathrm{post}}}
        \left(\frac{d}{h^2}+\chi_{\max}\right)
        \bigl(T_{\mathrm{QLSP}}+d^3\log N_x\bigr)
    \right),
    \label{eq:T-chi-full}
    \\
    &
    \widetilde{\mathcal O}\!\left(
        \frac{\log(1/\delta)}
             {b_{\Delta,0}\epsilon_{\mathrm{post}}}
        \left(\frac{d}{h^2}+\frac{R_{\max}d^2}{h^4}\right)
        \bigl(T_{\mathrm{QLSP}}+d^3\log N_x\bigr)
    \right).
    \label{eq:T-Rpv-full}
\end{align}
\end{theorem}
\begin{proof}
We apply Lemma~\ref{lem:quadratic-ratio-estimation} to the five physical statistics using the block-encoding normalization factors and gate complexities derived in Subsection~\ref{subsec:physical-observables}.

We first consider the three regional fractions. Each of these ratios lies in $[0,1]$, so we may choose $\rho=1$ in Lemma~\ref{lem:quadratic-ratio-estimation}. The block-encoding normalization factors are $\mathcal{O}(1)$ for the kinetic-energy observables and $\mathcal{O}(d)$ for both the viscous-dissipation and pressure-gradient observables. Combining these normalization factors with the regional block-encoding cost
\[
\widetilde{\mathcal O}(d^3\log N_x+T_D)
\]
and the denominator bounds in Eq.~\eqref{eq:denominator-lower-bounds} gives Eqs.~\eqref{eq:T-etaE}--\eqref{eq:T-etap}.

We next consider the two global ratios. For $\chi_\varepsilon$, the corresponding discrete ratio contains the prefactor $2/h^2$. The numerator and denominator observables have normalization factors $\mathcal{O}(d)$ and $\mathcal{O}(1)$, respectively. Using the upper bound $\chi_\varepsilon\le\chi_{\max}$ in Lemma~\ref{lem:quadratic-ratio-estimation} gives the factor
\[
\frac{d}{h^2}+\chi_{\max}.
\]
Together with the denominator bound
$\langle O_{E,\Omega}\rangle\ge b_{E,0}$,
this yields Eq.~\eqref{eq:T-chi-full}.

For $R_{pv}$, the corresponding discrete ratio contains the prefactor $h^2$. The numerator and denominator observables have normalization factors $\mathcal{O}(d)$ and $\mathcal{O}(d^2)$, respectively. Using the upper bound $R_{pv}\le R_{\max}$ gives
\[
\frac{d}{h^2}
+
\frac{R_{\max}d^2}{h^4}.
\]
Combining this with
$\langle O_{\Delta,\Omega}\rangle\ge b_{\Delta,0}h^4$
gives Eq.~\eqref{eq:T-Rpv-full}, which completes the proof.
\end{proof}
\section{End-to-end error and complexity analysis}
\label{sec:end-to-end}
In this section, we analyze the overall error and end-to-end complexity by combining the discretization error, the quantum linear system solution error, and the post-processing error. We choose $\gamma=1$, where $\gamma$ is the rank-one pressure-stabilization parameter in $K_{h,\gamma}$ introduced in Section~\ref{sec:quantum-compatible}. Throughout this section, $\epsilon>0$ denotes the target accuracy of the final physical quantity. We include the input and implementation errors in the QLSP solution-state error $\epsilon_x$, and include the observable block-encoding and estimation errors in $\epsilon_{\mathrm{post}}$. We first analyze the regional kinetic-energy fraction in detail, and then present the complexity estimates for the other physical quantities.

\subsection{End-to-end error of regional kinetic-energy fraction}
\label{subsec:end-to-end-error}

For a fixed smooth Stokes solution with \(\frac12\int_\Omega |\bm u|^2\,d\bm x>0\) and a fixed
grid-aligned region \(D \subseteq\Omega\), we consider the regional kinetic-energy
fraction \(\eta_E(D)\) defined in \eqref{eq:etaE}. Assume that
\(\langle O_{E,\Omega}\rangle\ge b_{E,0}>0\) uniformly in \(h\).
Let \(\widehat{\eta}_E(D)\) denote the classical estimate obtained
by applying the quantum ratio-estimation procedure to the observables
\(O_{E,D}\) and \(O_{E,\Omega}\) using the state prepared by the QLSP. Then we establish an end-to-end error bound for this estimate, as stated in the following theorem.
\begin{theorem}[End-to-end error of regional kinetic-energy fraction]
\label{thm:end-to-end-error}
For any target accuracy $\epsilon\in(0,1)$ and
failure probability $\delta\in(0,1)$, we can guarantee that
\begin{equation}
\label{eq:end-total-error}
\Pr\left(
\left|
\widehat{\eta}_E(D)- \eta_E(D)
\right|
\le\epsilon
\right)
\ge1-\delta
\end{equation}
by choosing
\begin{equation}
\label{eq:end-error-scaling}
h=\Theta(\epsilon^{1/2}),\qquad
\epsilon_x=\Theta(\epsilon),\qquad
\epsilon_{\mathrm{post}}=\Theta(\epsilon).
\end{equation}
\end{theorem}
\begin{proof}
We first bound the discretization error. The second-order convergence of the MAC discretization, together with the velocity collocation and midpoint quadrature, gives
\begin{equation}
\label{eq:end-disc-error}
\left|
\eta_E(D)- \frac{\langle O_{E,D}\rangle}{\langle O_{E,\Omega}\rangle}
\right|
=
\mathcal O_d(h^2).
\end{equation}
We next consider the error in the quantum solution state. According to Theorem~\ref{thm:transducer-qlsp}, the conditional QLSP output $\rho_h$ satisfies
\begin{equation}
\label{eq:end-qlsp-state-error}
\frac12
\left\|
\rho_h-|x_h\rangle\langle x_h|
\right\|_1
\le\epsilon_x.
\end{equation}
Hence, for any Hermitian observable $O$,
\[
\left|
\operatorname{Tr}(O\rho_h)
-\langle x_h|O|x_h\rangle
\right|
\le
2\|O\|\epsilon_x.
\]
Since $
0\preceq O_{E,D}\preceq O_{E,\Omega}\preceq I$ and
$\langle O_{E,\Omega}\rangle>0$, we have
\[
    0\le
    \frac{\langle O_{E,D}\rangle}
         {\langle O_{E,\Omega}\rangle}
    \le 1.
\] 
Furthermore, if
$\epsilon_x\le b_{E,0}/4$, then
\[
    \operatorname{Tr}(O_{E,\Omega}\rho_h)
    \ge b_{E,0}-2\epsilon_x
    \ge \frac{b_{E,0}}{2}.
\]
It follows from the ratio-stability bound that
\[
    \left|
    \frac{\operatorname{Tr}(O_{E,D}\rho_h)}
         {\operatorname{Tr}(O_{E,\Omega}\rho_h)}
    -\frac{\langle O_{E,D}\rangle}{\langle O_{E,\Omega}\rangle}
    \right|
    \le \frac{8\epsilon_x}{b_{E,0}}.
\]

Finally, with probability at least $1-\delta$, the post-processing procedure estimates the ratio associated with $\rho_h$ to additive error $\epsilon_{\mathrm{post}}$. Combining the discretization error, the QLSP solution-state error, and the post-processing error gives
\[
\left|
\widehat{\eta}_E(D)-\eta_E(D)
\right|
\le
C_dh^2
+
\frac{8\epsilon_x}{b_{E,0}}
+
\epsilon_{\mathrm{post}}.
\]
Choosing the constants in Eq.~\eqref{eq:end-error-scaling} sufficiently small such that each term on the right-hand side is at most $\epsilon/3$ gives Eq.~\eqref{eq:end-total-error}, which completes the proof.
\end{proof}

\subsection{End-to-end complexity}
\label{subsec:end-to-end-complexity}
\subsubsection{End-to-end complexity of kinetic-energy fraction}

We combine the error bounds of Theorem~\ref{thm:end-to-end-error}
with the costs of solution-state preparation and observable estimation
to obtain the gate complexity of estimating the regional
kinetic-energy fraction.

\begin{theorem}[End-to-end complexity of the regional kinetic-energy fraction]
\label{thm:end-kinetic-complexity}
Under the assumptions of Theorem~\ref{thm:end-to-end-error},
for any $\epsilon,\delta\in(0,1)$, the regional kinetic-energy
fraction $\eta_E(D)$ can be estimated to additive error $\epsilon$
with probability at least $1-\delta$ and gate complexity
\begin{equation}
\label{eq:end-E2E-simplified}
    \widetilde O_d\!\left(
        \epsilon^{-2}\log\frac{1}{\delta}
    \right).
\end{equation}
\end{theorem}

\begin{proof}
By Theorem~\ref{thm:end-to-end-error}, it suffices to choose
\[
    h=\Theta(\epsilon^{1/2}),\qquad
    \epsilon_x=\Theta(\epsilon),\qquad
    \epsilon_{\mathrm{post}}=\Theta(\epsilon),
\]
with sufficiently small constants.

Substituting the QLSP gate cost from Section~\ref{sec:qlsp}
into the amplitude-estimation bound of
Section~\ref{subsec:postprocessing-complexity} and using
$\epsilon_{\mathrm{post}}=\Theta(\epsilon)$ gives a gate
complexity of
\begin{equation}
\label{eq:end-E2E-final}
    \widetilde O\!\left(
        \frac{\log(1/\delta)}{b_{E,0}\epsilon}
        \left[
            \kappa_h C_K\log\frac{1}{\epsilon_x}
            + \kappa_h C_b
            + d^3\log N_x
            + T_D
        \right]
    \right).
\end{equation}
By Corollary~\ref{cor:Ktilde-kappa} and the choice of $h$,
\[
    \kappa_h=O_d(h^{-2})=O_d(\epsilon^{-1}).
\]
The lower bound $b_{E,0}$ is independent of $h$. For fixed $d$,
the stated implementation assumptions imply that $C_K$, $C_b$,
$d^3\log N_x$, and $T_D$ grow at most polylogarithmically in
$1/\epsilon$. Substituting these bounds into
\eqref{eq:end-E2E-final} yields \eqref{eq:end-E2E-simplified}.
\end{proof}

\subsubsection{End-to-end complexity of other physical outputs}

We have established the end-to-end complexity for the regional kinetic-energy fraction in the preceding subsection. The same analysis is also required for the other physical quantities introduced in Subsection~\ref{subsec:physical-ratio-statistics}. Their overall argument follows the same structure as that for the kinetic-energy fraction, but the required quantum readout precision can depend on the mesh size. For the kinetic-energy fraction, the denominator satisfies
$\langle O_{E,\Omega}\rangle=\Theta(1)$,
so estimating both the numerator and denominator to accuracy $\mathcal O(\epsilon)$ is sufficient to obtain a final physical error of order $\mathcal O(\epsilon)$. In contrast, the other observables can exhibit mesh-dependent expectation values. For example, for the regional viscous-dissipation fraction,
$\langle O_{\varepsilon,\Omega}\rangle=\Theta(h^2)$, and therefore the numerator and denominator must be estimated to accuracy $\mathcal O(\epsilon h^2)$ in order to achieve an $\mathcal O(\epsilon)$ error in $\eta_\varepsilon(D)$. 

The discretization consistency order can also vary among different physical quantities. Although the underlying MAC solution has the second-order discrete $L^2$ convergence established in Eq.~\eqref{eq:mac-p-L2}, this convergence order does not necessarily remain the same after applying discrete differential operators. For the kinetic-energy fraction, no discrete differentiation is involved, and the second-order consistency is retained. In contrast, for a quantity involving a first-order difference, such as the regional viscous-dissipation fraction, applying the discrete derivative to an $\mathcal O(h^2)$ solution error introduces a factor of $h^{-1}$ and results in an $\mathcal O(h)$ consistency error. Hence, a finer mesh is required to achieve the same target accuracy $\epsilon$ for such quantities.

To capture these two effects, we introduce two parameters. Let $r>0$ denote the discretization consistency order, such that the physical discretization error is
$\mathcal O_d(h^r)$,
and let $s\ge0$ denote the readout precision order, such that an expectation-value accuracy
$\mathcal O(\epsilon h^s)$
is sufficient to achieve an $\mathcal O(\epsilon)$ error in the final physical quantity. Under the block-encoding and ratio-stability assumptions established in the previous sections, we have the following general complexity estimate.

\begin{theorem}[General end-to-end complexity]
\label{thm:general-e2e-complexity}
For any $\epsilon,\delta\in(0,1)$, a physical statistic
with orders $(r,s)$ can be estimated to additive error
$\epsilon$, with failure probability at most $\delta$,
using gate complexity
\begin{equation}
\label{eq:output-cost-orders}
T_{\mathrm{E2E}}
=
\widetilde{\mathcal O}_d\left(
\epsilon^{-1-(s+2)/r}
\log\frac1\delta
\right).
\end{equation}
\end{theorem}
\begin{proof}
By the definition of the discretization order $r$, we choose
$h=\Theta(\epsilon^{1/r})$,
so that the discretization error is $\mathcal O(\epsilon)$.
With this mesh size, the readout order $s$ requires
expectation-value accuracy
$\mathcal O(\epsilon h^s)
=
\mathcal O\!\left(\epsilon^{1+s/r}\right).$

Applying Lemma~\ref{lem:quadratic-ratio-estimation}, together with
$T_{\mathrm{QLSP}}=\widetilde{\mathcal O}_d(h^{-2})$
and the polylogarithmic observable-implementation costs, gives \eqref{eq:output-cost-orders}
\end{proof}

For the five physical statistics introduced in
Subsection~\ref{subsec:physical-ratio-statistics}, the discretization
and readout orders $(r,s)$ are, in the order listed below,
\[
    (2,0),\quad (1,2),\quad (1,2),\quad (2,2),\quad (1,4).
\]
Substituting these pairs into the exponent $1+(s+2)/r$ in
Theorem~\ref{thm:general-e2e-complexity} gives the following bounds.
\begin{corollary}[End-to-end complexity of the physical outputs]
\label{cor:physical-output-complexities}
Consider the physical statistics $\eta_E(D)$, $\eta_\varepsilon(D)$,
$\eta_{\nabla p}(D)$, $\chi_\varepsilon$, and $R_{pv}$ defined in
\eqref{eq:etaE}--\eqref{eq:Rpv-h}. For any target accuracy
$\epsilon\in(0,1)$ and failure probability $\delta\in(0,1)$,
each statistic can be estimated to additive error $\epsilon$ with
probability at least $1-\delta$ and end-to-end gate complexity
\[
    \widetilde{\mathcal O}_d\!\left(
        \epsilon^{-p}\log\frac{1}{\delta}
    \right).
\]
The corresponding exponents $p$ are $2$, $5$, $5$, $3$, and $7$,
respectively.
\end{corollary}

\subsection{Comparison with classical MINRES}
\label{subsec:classical-comparison}

In this subsection, we compare our end-to-end quantum complexity with that of classical MINRES, a standard Krylov subspace method for solving symmetric indefinite linear systems~\cite{paige1975minres}. Specifically, for a symmetric nonsingular system whose spectrum is contained in $[-\beta,-\alpha]\cup[\alpha,\beta]$, with $0<\alpha\le\beta$, the standard two-interval MINRES convergence bound requires $\mathcal O(\kappa\log(1/\epsilon))$ iterations to reach relative residual accuracy $\epsilon$, where $\kappa:=\beta/\alpha$~\cite[Sec.~9]{benzi2005saddle}. For the sparse MAC system considered here, each MINRES iteration requires a matrix-vector multiplication, which costs $\mathcal O(N_h)$ operations. Consequently, using $N_h=\Theta_d(h^{-d})$ and $\kappa_h=\Theta_d(h^{-2})$, the MINRES cost is $\widetilde{\mathcal O}_d(h^{-d-2})$. For a physical output with discretization order $r$, we choose $h=\Theta(\epsilon^{1/r})$, which gives the scaling $\widetilde{\mathcal O}_d(\epsilon^{-(d+2)/r})$. The readout order $s$ does not change this leading accuracy exponent, since the corresponding tighter solver tolerance enters the MINRES iteration count only logarithmically.

This provides the unpreconditioned classical baseline. In practical Stokes solvers, however, MINRES is commonly combined with efficient preconditioners that can yield mesh-independent spectral bounds and iteration counts~\cite{benzi2005saddle,elman2014finite}. To account for this classical improvement and make the comparison more balanced, we consider three regimes below: neither method is preconditioned, both methods are preconditioned, and only classical MINRES is preconditioned. In each case, we compare the resulting accuracy exponents and determine the dimensions for which the quantum bound is asymptotically smaller.

\paragraph{No preconditioning on either side.}
Without preconditioning, the classical MINRES accuracy exponent is
$(d+2)/r$, whereas the corresponding quantum bound has exponent
$1+(s+2)/r$. Therefore, the quantum upper-bound exponent is smaller
whenever
$d>r+s$.

\paragraph{Preconditioning on both sides.}
For classical Stokes systems, efficient preconditioners can provide
mesh-independent spectral bounds and iteration counts
\cite{benzi2005saddle,elman2014finite}. Assuming near-linear
preconditioner application cost, the resulting MINRES complexity scales
as $$\widetilde{\mathcal O}_d(N_h)
=\widetilde{\mathcal O}_d(\epsilon^{-d/r}).$$
On the quantum side, if an efficient complete preconditioner reduces the
condition-number dependence to a polylogarithmic overhead while also
supporting the transformed right-hand side and recovery of the original
solution state, the corresponding complexity scales as
$$\widetilde{\mathcal O}_d(\epsilon^{-1-s/r}\log(1/\delta)).$$
Therefore, the quantum upper-bound exponent is smaller when
$d>r+s$.
We emphasize that this comparison is conditional on the existence of an efficient complete preconditioner compatible with the quantum algorithm. Such a preconditioner is not constructed in this work.

\paragraph{Classical preconditioning only.}
Finally, suppose that MINRES is efficiently preconditioned while the
quantum algorithm remains unpreconditioned. The classical accuracy
exponent is then $d/r$, whereas the quantum exponent remains
$1+(s+2)/r$. The quantum upper-bound exponent is therefore smaller
whenever $d>r+s+2.$

The resulting dimension thresholds for the five physical statistics
are summarized in Table~\ref{tab:quantum-classical-comparison}.

\begin{table}[!htbp]
\centering
\caption{Dimension thresholds for the end-to-end complexity comparison
between the quantum algorithm and classical MINRES for
$\eta_E(D)$~\eqref{eq:etaE},
$\eta_\varepsilon(D)$~\eqref{eq:etaepsilon},
$\eta_{\nabla p}(D)$~\eqref{eq:etap},
$\chi_\varepsilon$~\eqref{eq:chi-h}, and
$R_{pv}$~\eqref{eq:Rpv-h}.
Here $r$ denotes the discretization consistency order,
$|\mathcal R-\mathcal R_h|=\mathcal O_d(h^r)$, and $s$
the readout order, for which expectation-value accuracy
$\mathcal O(\epsilon h^s)$ suffices for target accuracy
$\epsilon$. ``Neither'' means that neither method is
preconditioned, ``Both'' means that both methods are
preconditioned, and ``Classical only'' means that only
MINRES is preconditioned. The entries give the smallest
integer dimension $d$ for which the quantum bound has a
strictly smaller accuracy exponent than the corresponding
MINRES bound. The ``Both'' comparison is conditional on an
efficient complete quantum preconditioner.}
\label{tab:quantum-classical-comparison}
\setlength{\tabcolsep}{5pt}
\begin{tabular}{lcccc}
\toprule
Observable & $(r,s)$ & Neither & Both
& Classical only\\
\midrule
$\eta_E$
& $(2,0)$ & $d\ge3$ & $d\ge3$ & $d\ge5$\\
$\eta_\varepsilon$
& $(1,2)$ & $d\ge4$ & $d\ge4$ & $d\ge6$\\
$\eta_{\nabla p}$
& $(1,2)$ & $d\ge4$ & $d\ge4$ & $d\ge6$\\
$\chi_\varepsilon$
& $(2,2)$ & $d\ge5$ & $d\ge5$ & $d\ge7$\\
$R_{pv}$
& $(1,4)$ & $d\ge6$ & $d\ge6$ & $d\ge8$\\
\bottomrule
\end{tabular}
\end{table}
\section{Conclusion}
\label{sec:conclusion}

We have developed an end-to-end quantum algorithm
for the steady Stokes equations, covering the
computational pipeline from MAC discretization to
the estimation of physical observables. By applying
rank-one stabilization to the pressure nullspace,
we obtain a quantum-compatible linear system that
preserves the local structure of the MAC discretization
and favorable spectral properties. Efficient quantum
input constructions and a transducer-based quantum
linear-system solver are then combined with quantum
postprocessing to estimate physically relevant
quadratic observables and their ratios without
reconstructing the full solution. The analysis
incorporates discretization, quantum linear-system
solving, and observable estimation, demonstrating a quantum advantage in computational complexity over classical MINRES within the identified ranges of the spatial dimension $d$.

Several directions remain for future
research. One important direction is the development
of efficient quantum preconditioners that reduce
the overall computational cost, including state
preparation and solution recovery. Another is the
extension of the framework to more general boundary
conditions and discretizations. More broadly,
extending these techniques to other structured
saddle-point problems, including mixed finite-element
systems and coupled flow problems, may further
expand the applicability of quantum algorithms
in scientific computing.


\bibliographystyle{unsrt}
\bibliography{ref}

@article{harlow1965mac,
  author  = {Harlow, Francis H. and Welch, J. Eddie},
  title   = {Numerical Calculation of Time-Dependent Viscous Incompressible Flow of Fluid with Free Surface},
  journal = {The Physics of Fluids},
  year    = {1965},
  volume  = {8},
  number  = {12},
  pages   = {2182--2189},
  doi     = {10.1063/1.1761178}
}

@article{stokesmac2order,
  author   = {Dong, Haixia and Ying, Wenjun and Zhang, Jiwei},
  title    = {Maximum Error Estimates of a {MAC} Scheme for {Stokes} Equations with {Dirichlet} Boundary Conditions},
  journal  = {Applied Numerical Mathematics},
  year     = {2020},
  volume   = {150},
  pages    = {149--163},
  doi      = {10.1016/j.apnum.2019.09.017}
}

@article{benzi2005saddle,
  author  = {Benzi, Michele and Golub, Gene H. and Liesen, J{\"o}rg},
  title   = {Numerical Solution of Saddle Point Problems},
  journal = {Acta Numerica},
  year    = {2005},
  volume  = {14},
  pages   = {1--137},
  doi     = {10.1017/S0962492904000212}
}

@book{elman2014finite,
  author    = {Elman, Howard C. and Silvester, David J. and Wathen, Andrew J.},
  title     = {Finite Elements and Fast Iterative Solvers: With Applications in Incompressible Fluid Dynamics},
  edition   = {2},
  publisher = {Oxford University Press},
  address   = {Oxford},
  year      = {2014},
  doi       = {10.1093/acprof:oso/9780199678792.001.0001},
  isbn      = {978-0-19-967879-2}
}

@article{paige1975minres,
  author  = {Paige, Christopher C. and Saunders, Michael A.},
  title   = {Solution of Sparse Indefinite Systems of Linear Equations},
  journal = {SIAM Journal on Numerical Analysis},
  year    = {1975},
  volume  = {12},
  number  = {4},
  pages   = {617--629},
  doi     = {10.1137/0712047}
}

@article{harrow2009hhl,
  author  = {Harrow, Aram W. and Hassidim, Avinatan and Lloyd, Seth},
  title   = {Quantum Algorithm for Linear Systems of Equations},
  journal = {Physical Review Letters},
  year    = {2009},
  volume  = {103},
  number  = {15},
  pages   = {150502},
  doi     = {10.1103/PhysRevLett.103.150502}
}

@article{childs2017qlsp,
  author  = {Childs, Andrew M. and Kothari, Robin and Somma, Rolando D.},
  title   = {Quantum Algorithm for Systems of Linear Equations with Exponentially Improved Dependence on Precision},
  journal = {SIAM Journal on Computing},
  year    = {2017},
  volume  = {46},
  number  = {6},
  pages   = {1920--1950},
  doi     = {10.1137/16M1087072}
}

@inproceedings{gilyen2019qsvt,
  author    = {Gily{\'e}n, Andr{\'a}s and Su, Yuan and Low, Guang Hao and Wiebe, Nathan},
  title     = {Quantum Singular Value Transformation and Beyond: Exponential Improvements for Quantum Matrix Arithmetics},
  booktitle = {Proceedings of the 51st Annual ACM SIGACT Symposium on Theory of Computing},
  year      = {2019},
  pages     = {193--204},
  publisher = {Association for Computing Machinery},
  doi       = {10.1145/3313276.3316366}
}

@article{subasi2019adiabatic,
  author  = {Suba{\c{s}}{\i}, Yi{\u{g}}it and Somma, Rolando D. and Orsucci, Davide},
  title   = {Quantum Algorithms for Systems of Linear Equations Inspired by Adiabatic Quantum Computing},
  journal = {Physical Review Letters},
  year    = {2019},
  volume  = {122},
  number  = {6},
  pages   = {060504},
  doi     = {10.1103/PhysRevLett.122.060504}
}

@article{costa2022optimal,
  author  = {Costa, Pedro C. S. and An, Dong and Sanders, Yuval R. and Su, Yuan and Babbush, Ryan and Berry, Dominic W.},
  title   = {Optimal Scaling Quantum Linear-Systems Solver via Discrete Adiabatic Theorem},
  journal = {PRX Quantum},
  year    = {2022},
  volume  = {3},
  number  = {4},
  pages   = {040303},
  doi     = {10.1103/PRXQuantum.3.040303}
}

@article{meng2023hydrodynamic,
  author  = {Meng, Zhaoyuan and Yang, Yue},
  title   = {Quantum Computing of Fluid Dynamics Using the Hydrodynamic {Schr\"odinger} Equation},
  journal = {Physical Review Research},
  year    = {2023},
  volume  = {5},
  number  = {3},
  pages   = {033182},
  doi     = {10.1103/PhysRevResearch.5.033182}
}

@article{wang2025qlbm,
  author  = {Wang, Boyuan and Meng, Zhaoyuan and Zhao, Yaomin and Yang, Yue},
  title   = {Quantum Lattice {Boltzmann} Method for Simulating Nonlinear Fluid Dynamics},
  journal = {npj Quantum Information},
  year    = {2025},
  volume  = {11},
  pages   = {196},
  doi     = {10.1038/s41534-025-01142-6}
}

@article{liu2024stokesvqls,
  author  = {Liu, Yangyang and Chen, Zhen and Shu, Chang and Rebentrost, Patrick and Liu, Yaguang and Chew, S. C. and Khoo, B. C. and Cui, Y. D.},
  title   = {A Variational Quantum Algorithm-Based Numerical Method for Solving Potential and {Stokes} Flows},
  journal = {Ocean Engineering},
  year    = {2024},
  volume  = {292},
  pages   = {116494},
  doi     = {10.1016/j.oceaneng.2023.116494}
}

@misc{jin2026schrodingerisation,
  author        = {Jin, Shi and Tang, Jiaqi and Zhai, Qilong and Zhang, Lei},
  title         = {Quantum Simulation of {Stokes} Flow via {Schr\"odingerisation} and Artificial Compressibility},
  year          = {2026},
  eprint        = {2607.00281},
  archiveprefix = {arXiv},
  primaryclass  = {math.NA},
  doi           = {10.48550/arXiv.2607.00281}
}

@article{montanaro2016fem,
  author  = {Montanaro, Ashley and Pallister, Sam},
  title   = {Quantum Algorithms and the Finite Element Method},
  journal = {Physical Review A},
  year    = {2016},
  volume  = {93},
  number  = {3},
  pages   = {032324},
  doi     = {10.1103/PhysRevA.93.032324}
}

@article{haah2017tomography,
  author  = {Haah, Jeongwan and Harrow, Aram W. and Ji, Zhengfeng and Wu, Xiaodi and Yu, Nengkun},
  title   = {Sample-Optimal Tomography of Quantum States},
  journal = {IEEE Transactions on Information Theory},
  year    = {2017},
  volume  = {63},
  number  = {9},
  pages   = {5628--5641},
  doi     = {10.1109/TIT.2017.2719044}
}

@incollection{brassard2002amplitude,
  author    = {Brassard, Gilles and H{\o}yer, Peter and Mosca, Michele and Tapp, Alain},
  title     = {Quantum Amplitude Amplification and Estimation},
  booktitle = {Quantum Computation and Information},
  series    = {Contemporary Mathematics},
  volume    = {305},
  pages     = {53--74},
  publisher = {American Mathematical Society},
  year      = {2002},
  doi       = {10.1090/conm/305/05215}
}

@article{clader2013preconditioned,
  author  = {Clader, B. David and Jacobs, Bryan C. and Sprouse, Chad R.},
  title   = {Preconditioned Quantum Linear System Algorithm},
  journal = {Physical Review Letters},
  year    = {2013},
  volume  = {110},
  number  = {25},
  pages   = {250504},
  doi     = {10.1103/PhysRevLett.110.250504}
}

@article{tong2021preconditioning,
  author  = {Tong, Yu and An, Dong and Wiebe, Nathan and Lin, Lin},
  title   = {Fast Inversion, Preconditioned Quantum Linear System Solvers, Fast {Green's}-Function Computation, and Fast Evaluation of Matrix Functions},
  journal = {Physical Review A},
  year    = {2021},
  volume  = {104},
  number  = {3},
  pages   = {032422},
  doi     = {10.1103/PhysRevA.104.032422}
}

@article{surveyqlsp,
  title = {Quantum linear system solvers: A survey of algorithms and applications},
  author = {Morales, Mauro E. S. and Pira, Lirand\"e and Schleich, Philipp and Koor, Kelvin and Costa, Pedro C. S. and An, Dong and Aspuru-Guzik, Al\'an and Lin, Lin and Rebentrost, Patrick and Berry, Dominic W.},
  journal = {Rev. Mod. Phys.},
  volume = {98},
  issue = {2},
  pages = {025005},
  numpages = {36},
  year = {2026},
  month = {6},
  publisher = {American Physical Society},
  doi = {10.1103/x6gh-d8gh},
  url = {https://link.aps.org/doi/10.1103/x6gh-d8gh}
}

@article{an2022aqc,
  author    = {An, Dong and Lin, Lin},
  title     = {Quantum Linear System Solver Based on Time-Optimal
               Adiabatic Quantum Computing and Quantum Approximate
               Optimization Algorithm},
  journal   = {ACM Transactions on Quantum Computing},
  year      = {2022},
  volume    = {3},
  number    = {2},
  articleno = {5},
  numpages  = {28},
  publisher = {Association for Computing Machinery},
  address   = {New York, NY, USA},
  doi       = {10.1145/3498331},
  url       = {https://doi.org/10.1145/3498331}
}

@article{shin1997infsup,
 author={Shin, Dongho and Strikwerda, John C.},
 title={Inf-sup conditions for finite-difference approximations of the {Stokes} equations},
 journal={Journal of the Australian Mathematical Society. Series B. Applied Mathematics},
 volume={39}, number={1}, pages={121--134}, year={1997},
 doi={10.1017/S0334270000009255}
}

@article{grover2000synthesis,
  author = {Grover, Lov K.},
  title = {Synthesis of Quantum Superpositions by Quantum Computation},
  journal = {Physical Review Letters},
  year = {2000},
  volume = {85},
  number = {6},
  pages = {1334--1337},
  doi = {10.1103/PhysRevLett.85.1334}
}

@article{sifuentes2015randomized,
  author  = {Sifuentes, Josef and Gimbutas, Zydrunas and Greengard, Leslie},
  title   = {Randomized Methods for Rank-Deficient Linear Systems},
  journal = {Electronic Transactions on Numerical Analysis},
  year    = {2015},
  volume  = {44},
  pages   = {177--188},
  url     = {https://tsapps.nist.gov/publication/get_pdf.cfm?pub_id=915064}
}

@misc{huang2025regularization,
  author        = {Huang, Weizhang and Wang, Zhuoran},
  title         = {A General Regularization Strategy for Singular {Stokes} Problems and Convergence Analysis for Corresponding Discretization and Iterative Solution},
  year          = {2025},
  eprint        = {2505.10404},
  archivePrefix = {arXiv},
  primaryClass  = {math.NA},
  doi           = {10.48550/arXiv.2505.10404}
}

@misc{mcardle2025arithmetic,
  author = {McArdle, Sam and Gily{\'e}n, Andr{\'a}s and Berta, Mario},
  title = {Quantum state preparation without coherent arithmetic},
  year = {2025},
  eprint = {2210.14892v2},
  archivePrefix = {arXiv},
  primaryClass = {quant-ph},
  url = {https://arxiv.org/abs/2210.14892v2}
}

@article{gonzalez2024polynomial,
  author = {Gonzalez-Conde, Javier and Watts, Thomas W. and Rodriguez-Grasa, Pablo and Sanz, Mikel},
  title = {Efficient quantum amplitude encoding of polynomial functions},
  journal = {Quantum},
  volume = {8},
  pages = {1297},
  year = {2024},
  doi = {10.22331/q-2024-03-21-1297}
}

@article{rosenkranz2025multivariate,
  author = {Rosenkranz, Matthias and Brunner, Eric and Marin-Sanchez, Gabriel and Fitzpatrick, Nathan and Dilkes, Silas and Tang, Yao and Kikuchi, Yuta and Benedetti, Marcello},
  title = {Quantum state preparation for multivariate functions},
  journal = {Quantum},
  volume = {9},
  pages = {1703},
  year = {2025},
  doi = {10.22331/q-2025-04-09-1703}
}

@article{rossi2022mqsp,
  author = {Rossi, Zane M. and Chuang, Isaac L.},
  title = {Multivariable quantum signal processing ({M-QSP}): prophecies of the two-headed oracle},
  journal = {Quantum},
  volume = {6},
  pages = {811},
  year = {2022},
  doi = {10.22331/q-2022-09-20-811}
}

@article{mori2024mqspcomment,
  author = {Mori, Hitomi and Mizuta, Kaoru and Fujii, Keisuke},
  title = {Comment on ``Multivariable quantum signal processing ({M-QSP}): prophecies of the two-headed oracle''},
  journal = {Quantum},
  volume = {8},
  pages = {1512},
  year = {2024},
  doi = {10.22331/q-2024-10-29-1512}
}

@misc{grover2002integrable,
  author = {Grover, Lov and Rudolph, Terry},
  title = {Creating superpositions that correspond to efficiently integrable probability distributions},
  year = {2002},
  eprint = {quant-ph/0208112},
  archivePrefix = {arXiv},
  url = {https://arxiv.org/abs/quant-ph/0208112}
}

@misc{low2026multivariatequantumsignalprocessing,
      title={Multivariate Quantum Signal Processing}, 
      author={Guang Hao Low},
      year={2026},
      eprint={2610.01125},
      archivePrefix={arXiv},
      primaryClass={quant-ph},
      url={https://arxiv.org/abs/2610.01125}, 
}

@misc{gao2026simultaneouslyqueryoptimalquantumlinearsystem,
      title={Simultaneously Query-Optimal Quantum Linear-System Algorithm}, 
      author={Minbo Gao and Zhengfeng Ji and Chenghua Liu},
      year={2026},
      eprint={2609.33686},
      archivePrefix={arXiv},
      primaryClass={quant-ph},
      url={https://arxiv.org/abs/2609.33686}, 
}

@article{camps2024explicit,
  title   = {Explicit Quantum Circuits for Block Encodings of Certain Sparse Matrices},
  author  = {Camps, Daan and Lin, Lin and Van Beeumen, Roel and Yang, Chao},
  journal = {SIAM Journal on Matrix Analysis and Applications},
  volume  = {45},
  number  = {1},
  pages   = {801--827},
  year    = {2024},
  doi     = {10.1137/22M1484298}
}

@misc{dalzell2024shortcut,
  author        = {Dalzell, Alexander M.},
  title         = {A shortcut to an optimal quantum linear system solver},
  year          = {2024},
  eprint        = {2406.12086},
  archivePrefix = {arXiv},
  primaryClass  = {quant-ph},
  doi           = {10.48550/arXiv.2406.12086},
  url           = {https://arxiv.org/abs/2406.12086}
}

@article{low2024quantum,
  author        = {Low, Guang Hao and Su, Yuan},
  title         = {Quantum linear system algorithm with optimal queries
                   to initial state preparation},
  journal       = {Quantum},
  volume        = {10},
  pages         = {2041},
  year          = {2026},
  doi           = {10.22331/q-2026-03-23-2041},
  eprint        = {2410.18178},
  archivePrefix = {arXiv},
  primaryClass  = {quant-ph}
}

@article{costa2025lower,
  author  = {Costa, Pedro C. S. and An, Dong and
             Babbush, Ryan and Berry, Dominic W.},
  title   = {The discrete adiabatic quantum linear system solver
             has lower constant factors than the randomized
             adiabatic solver},
  journal = {Quantum},
  volume  = {9},
  pages   = {1887},
  year    = {2025},
  doi     = {10.22331/q-2025-10-20-1887},
  eprint  = {2312.07690},
  archivePrefix = {arXiv}
}

@article{somma2021verification,
  author  = {Somma, Rolando D. and Suba{\c{s}}{\i}, Yi{\u{g}}it},
  title   = {Complexity of Quantum State Verification
             in the Quantum Linear Systems Problem},
  journal = {PRX Quantum},
  volume  = {2},
  pages   = {010315},
  year    = {2021},
  doi     = {10.1103/PRXQuantum.2.010315},
  eprint  = {2007.15698},
  archivePrefix = {arXiv}
}

@article{belovs2024taming,
  author        = {Belovs, Aleksandrs and Jeffery, Stacey and Yolcu, Duyal},
  title         = {Taming Quantum Time Complexity},
  journal       = {Quantum},
  volume        = {8},
  pages         = {1444},
  year          = {2024},
  doi           = {10.22331/q-2024-08-23-1444},
  eprint        = {2311.15873},
  archivePrefix = {arXiv},
  primaryClass  = {quant-ph}
}


\appendix
\section{Proof of the Main Result}
\label{app:proof-main}

\subsection{Single-point pressure pinning}
\label{app:single-point-pinning}

A standard approach to removing the constant-pressure nullspace is to fix the pressure at one cell. Let $i_0\in\{1,\ldots,N_p\}$ be a prescribed pressure index and impose
\begin{equation}
\label{eq:pin-condition}
    p_{i_0}=0.
\end{equation}
Define
\[
Q_h^{\mathrm{pin}}
:=
\left\{
\bm p\in\mathbb{R}^{N_p}:p_{i_0}=0
\right\},
\]
and let $J\in\mathbb{R}^{N_p\times(N_p-1)}$ be the canonical isometric embedding obtained by inserting a zero at the $i_0$-th coordinate. Then,
\begin{equation}
\label{eq:J-properties}
    J^TJ=I,
    \qquad
    \operatorname{Ran}(J)=Q_h^{\mathrm{pin}}.
\end{equation}
Every $\bm p\in Q_h^{\mathrm{pin}}$ can be uniquely written as $\bm p=J\bm q$ for some $\bm q\in\mathbb{R}^{N_p-1}$. Substituting $\bm p=J\bm q$ into the MAC system gives the pinned saddle-point system
\begin{equation}
\label{eq:Kpin}
    K_h^{\mathrm{pin}}
    \begin{bmatrix}
        \bm u\\
        \bm q
    \end{bmatrix}
    =
    \begin{bmatrix}
        \bm f\\
        \bm 0
    \end{bmatrix},
    \qquad
    K_h^{\mathrm{pin}}
    :=
    \begin{bmatrix}
        A_h & B_h^TJ\\
        J^TB_h & 0
    \end{bmatrix}.
\end{equation}
Although this formulation preserves the local sparsity of the MAC stencil, its conditioning deteriorates as the mesh is refined.

\begin{proposition}[Spectral degradation under single-point pinning]
\label{prop:single-point-pinning}
The matrix $K_h^{\mathrm{pin}}$ is nonsingular. If $(\bm u,\bm q)$ solves Eq.~\eqref{eq:Kpin} and $\bm p=J\bm q$, then $(\bm u,\bm p)$ is precisely the solution of the MAC equations subject to Eq.~\eqref{eq:pin-condition}. Furthermore,
\[
    \kappa_2\!\left(K_h^{\mathrm{pin}}\right)
    =
    \Theta_d\!\left(h^{-(d+2)}\right).
\]
\end{proposition}

\begin{proof}
Throughout the proof, all asymptotic constants may depend on the fixed dimension $d$. Let
\[
e:=N_p^{-1/2}(1,\ldots,1)^T
\]
and define the orthogonal projector onto the zero-mean pressure space $Q_{0,h}=e^\perp$ as
\[
P_0:=I-ee^T.
\]
We denote the full and pinned pressure Schur complements by
\[
    S_h:=B_hA_h^{-1}B_h^T,
    \qquad
    C_h:=J^TB_h,
    \qquad
    S_h^{\mathrm{pin}}
    :=
    C_hA_h^{-1}C_h^T
    =
    J^TS_hJ.
\]

\paragraph{Step 1: Equivalence with the pinned MAC equations.}
Suppose that $(\bm u,\bm q)$ solves Eq.~\eqref{eq:Kpin}. Then,
\[
A_h\bm u+B_h^TJ\bm q=\bm f,
\qquad
J^TB_h\bm u=\bm 0.
\]
Setting $\bm p=J\bm q$ gives $p_{i_0}=0$ and
\[
A_h\bm u+B_h^T\bm p=\bm f.
\]
Since $B_h^Te=\bm 0$, we have
\[
e^TB_h\bm u
=
(B_h^Te)^T\bm u
=
0,
\]
so $B_h\bm u\in e^\perp$. On the other hand, $J^TB_h\bm u=\bm 0$ implies that all entries of $B_h\bm u$ except possibly the $i_0$-th entry vanish. Since $B_h\bm u$ has zero mean, the remaining entry must also vanish. Therefore,
\[
B_h\bm u=\bm 0.
\]
Conversely, any solution $(\bm u,\bm p)$ of the MAC equations satisfying $p_{i_0}=0$ admits a unique representation $\bm p=J\bm q$ and hence solves Eq.~\eqref{eq:Kpin}.

\paragraph{Step 2: Sharp projection bound on $Q_h^{\mathrm{pin}}$.}
We first show that, for every $\bm p\in Q_h^{\mathrm{pin}}$,
\begin{equation}
\label{eq:pin-projection-bound}
    \|P_0\bm p\|_2^2
    \ge
    \frac{1}{N_p}\|\bm p\|_2^2.
\end{equation}
Without loss of generality, let $i_0=1$, so that $p_1=0$. By the Cauchy--Schwarz inequality,
\begin{align*}
    \|P_0\bm p\|_2^2
    &=
    \|\bm p\|_2^2-|e^T\bm p|^2\\
    &=
    \|\bm p\|_2^2
    -
    \frac{1}{N_p}
    \left|
        \sum_{j=2}^{N_p}p_j
    \right|^2\\
    &\ge
    \|\bm p\|_2^2
    -
    \frac{N_p-1}{N_p}
    \sum_{j=2}^{N_p}|p_j|^2\\
    &=
    \frac{1}{N_p}\|\bm p\|_2^2.
\end{align*}
The bound is sharp. Indeed, for
\[
\bm p_*:=(0,1,\ldots,1)^T\in Q_h^{\mathrm{pin}},
\]
we have
\[
\frac{\|P_0\bm p_*\|_2^2}{\|\bm p_*\|_2^2}
=
\frac{1}{N_p}.
\]

\paragraph{Step 3: Spectrum of $S_h^{\mathrm{pin}}$ and nonsingularity.}
Since $B_h^Te=\bm 0$, we have $S_he=\bm 0$ and
\[
S_h=P_0S_hP_0.
\]
By the discrete MAC inf--sup condition, there exist constants $s_{0,d},s_{1,d}>0$, independent of $h$, such that
\begin{equation}
\label{eq:app-Schur-P0}
    s_{0,d}\|P_0\bm p\|_2^2
    \le
    \bm p^TS_h\bm p
    \le
    s_{1,d}\|P_0\bm p\|_2^2,
    \qquad
    \forall\,\bm p\in\mathbb{R}^{N_p}.
\end{equation}
For any $\bm q\in\mathbb{R}^{N_p-1}$, let
\[
\bm p=J\bm q\in Q_h^{\mathrm{pin}}.
\]
Since $J^TJ=I$, we have $\|\bm p\|_2=\|\bm q\|_2$. Combining Eqs.~\eqref{eq:pin-projection-bound} and \eqref{eq:app-Schur-P0} gives
\[
    \frac{s_{0,d}}{N_p}\|\bm q\|_2^2
    \le
    \bm q^TS_h^{\mathrm{pin}}\bm q
    \le
    s_{1,d}\|\bm q\|_2^2.
\]
Therefore, $S_h^{\mathrm{pin}}$ is symmetric positive definite and
\[
\lambda_{\min}(S_h^{\mathrm{pin}})
\ge
\frac{s_{0,d}}{N_p},
\qquad
\lambda_{\max}(S_h^{\mathrm{pin}})
=
O_d(1).
\]

To obtain the matching upper bound for the smallest eigenvalue, write $\bm p_*=J\bm q_*$ for the sharp vector in Step~2. Then,
\[
    \frac{\bm q_*^TS_h^{\mathrm{pin}}\bm q_*}
         {\|\bm q_*\|_2^2}
    =
    \frac{\bm p_*^TS_h\bm p_*}
         {\|\bm p_*\|_2^2}
    \le
    s_{1,d}
    \frac{\|P_0\bm p_*\|_2^2}
         {\|\bm p_*\|_2^2}
    =
    \frac{s_{1,d}}{N_p}.
\]
Hence,
\[
\lambda_{\min}(S_h^{\mathrm{pin}})
=
\Theta_d(N_p^{-1}),
\]
and therefore
\begin{equation}
\label{eq:Spin-inverse}
    \left\|
        (S_h^{\mathrm{pin}})^{-1}
    \right\|_2
    =
    \Theta_d(N_p).
\end{equation}
Since both $A_h$ and $S_h^{\mathrm{pin}}$ are symmetric positive definite, $K_h^{\mathrm{pin}}$ is nonsingular.

\paragraph{Step 4: Condition number estimate.}
The inverse of $K_h^{\mathrm{pin}}$ is given by
\begin{equation}
\label{eq:Kpin-inverse}
    (K_h^{\mathrm{pin}})^{-1}
    =
    \begin{bmatrix}
        A_h^{-1}
        -
        A_h^{-1}C_h^T
        (S_h^{\mathrm{pin}})^{-1}
        C_hA_h^{-1}
        &
        A_h^{-1}C_h^T
        (S_h^{\mathrm{pin}})^{-1}
        \\[1mm]
        (S_h^{\mathrm{pin}})^{-1}
        C_hA_h^{-1}
        &
        -(S_h^{\mathrm{pin}})^{-1}
    \end{bmatrix}.
\end{equation}
The standard spectral bound for the velocity block gives
\[
\|A_h^{-1}\|_2=O_d(1).
\]
Moreover,
\[
    \|A_h^{-1}C_h^T\|_2
    \le
    \|A_h^{-1/2}\|_2
    \|A_h^{-1/2}C_h^T\|_2
    =
    \|A_h^{-1/2}\|_2
    \|S_h^{\mathrm{pin}}\|_2^{1/2}
    =
    O_d(1).
\]
Using Eq.~\eqref{eq:Spin-inverse} in the blocks of Eq.~\eqref{eq:Kpin-inverse} gives
\[
\left\|
    (K_h^{\mathrm{pin}})^{-1}
\right\|_2
=
O_d(N_p).
\]
On the other hand, the lower-right block gives
\[
\left\|
    (K_h^{\mathrm{pin}})^{-1}
\right\|_2
\ge
\left\|
    (S_h^{\mathrm{pin}})^{-1}
\right\|_2
=
\Theta_d(N_p).
\]
Thus,
\[
    \left\|
        (K_h^{\mathrm{pin}})^{-1}
    \right\|_2
    =
    \Theta_d(N_p).
\]

Finally, using
\[
\|A_h\|_2=\Theta_d(h^{-2}),
\qquad
\|J^TB_h\|_2=O_d(h^{-1}),
\]
we obtain
\[
    \Omega_d(h^{-2})
    =
    \|A_h\|_2
    \le
    \|K_h^{\mathrm{pin}}\|_2
    \le
    \|A_h\|_2+\|J^TB_h\|_2
    =
    O_d(h^{-2}).
\]
Therefore,
\[
\|K_h^{\mathrm{pin}}\|_2
=
\Theta_d(h^{-2}).
\]
Since $N_p=h^{-d}$, we conclude that
\[
    \kappa_2\!\left(K_h^{\mathrm{pin}}\right)
    =
    \|K_h^{\mathrm{pin}}\|_2
    \left\|
        (K_h^{\mathrm{pin}})^{-1}
    \right\|_2
    =
    \Theta_d\!\left(
        h^{-(d+2)}
    \right),
\]
which completes the proof.
\end{proof}

\subsection{The orthonormal zero-mean formulation}
\label{app:zero-mean-condition-number}

An alternative is to work directly in the zero-mean pressure space. Let $Z\in\mathbb{R}^{N_p\times(N_p-1)}$ be a matrix satisfying
\begin{equation}
\label{eq:Z-orthogonal}
    Z^TZ=I,
    \qquad
    Z^Te=0,
    \qquad
    \operatorname{Ran}(Z)=Q_{0,h}=e^\perp,
\end{equation}
so that $ZZ^T=I-ee^T$. Writing the pressure as $\bm p=Z\bm q$ with $\bm q\in\mathbb{R}^{N_p-1}$ gives the reduced zero-mean system
\begin{equation}
\label{eq:K0hat}
    \widehat K_{0,h}
    \begin{bmatrix}
        \bm u\\
        \bm q
    \end{bmatrix}
    =
    \begin{bmatrix}
        \bm f\\
        \bm 0
    \end{bmatrix},
    \qquad
    \widehat K_{0,h}
    :=
    \begin{bmatrix}
        A_h & B_h^TZ\\
        Z^TB_h & 0
    \end{bmatrix}.
\end{equation}

\begin{proposition}[Zero-mean formulation]
\label{prop:zero-mean-formulation}
The matrix $\widehat K_{0,h}$ is nonsingular. If $(\bm u,\bm q)$ solves \eqref{eq:K0hat} and $\bm p=Z\bm q$, then $(\bm u,\bm p)$ is precisely the unique MAC solution satisfying the zero-mean pressure condition $e^T\bm p=0$. Furthermore,
\[
    \kappa_2\!\left(\widehat K_{0,h}\right)
    =
    \Theta_d(h^{-2}).
\]
\end{proposition}

\begin{proof}
Let $C_{0,h}:=Z^TB_h$ and define the corresponding Schur complement as
\[
    S_{0,h}:=C_{0,h}A_h^{-1}C_{0,h}^T=Z^TS_hZ.
\]

\paragraph{Step 1: Equivalence with the zero-mean MAC equations.}
Suppose that $(\bm u,\bm q)$ solves \eqref{eq:K0hat}, i.e., $A_h\bm u+B_h^TZ\bm q=\bm f$ and $Z^TB_h\bm u=\bm 0$. Setting $\bm p=Z\bm q$ gives $A_h\bm u+B_h^T\bm p=\bm f$ and $e^T\bm p=e^TZ\bm q=0$. Since $e^TB_h\bm u=(B_h^Te)^T\bm u=0$, we have $B_h\bm u\in e^\perp$, and hence
\[
    B_h\bm u=(I-ee^T)B_h\bm u=ZZ^TB_h\bm u=\bm 0.
\]
Therefore, $(\bm u,\bm p)$ is the zero-mean solution of the MAC equations. Conversely, any MAC solution $(\bm u,\bm p)$ with $\bm p\in e^\perp=\operatorname{Ran}(Z)$ admits a unique representation $\bm p=Z\bm q$ with $\bm q\in\mathbb{R}^{N_p-1}$, and $(\bm u,\bm q)$ solves \eqref{eq:K0hat}.

\paragraph{Step 2: Uniform spectrum of $S_{0,h}$ and nonsingularity.}
For any $\bm q\in\mathbb{R}^{N_p-1}$, let $\bm p=Z\bm q$. Then $\bm p\in e^\perp$ and $\|\bm p\|_2=\|\bm q\|_2$. Applying the uniform Schur-complement bounds on $e^\perp$ gives
\[
    s_{0,d}\|\bm q\|_2^2
    \le
    (Z\bm q)^TS_h(Z\bm q)
    =
    \bm q^TS_{0,h}\bm q
    \le
    s_{1,d}\|\bm q\|_2^2.
\]
Thus, $s_{0,d}I\preceq S_{0,h}\preceq s_{1,d}I$. Therefore, $S_{0,h}$ is symmetric positive definite with $\|S_{0,h}\|_2=O_d(1)$ and $\|S_{0,h}^{-1}\|_2=\Theta_d(1)$. Since both $A_h$ and $S_{0,h}$ are symmetric positive definite, $\widehat K_{0,h}$ is nonsingular.

\paragraph{Step 3: Condition number estimate.}
The inverse of $\widehat K_{0,h}$ is given by
\begin{equation}
\label{eq:K0-inverse}
    \widehat K_{0,h}^{-1}
    =
    \begin{bmatrix}
        A_h^{-1} - A_h^{-1}C_{0,h}^TS_{0,h}^{-1}C_{0,h}A_h^{-1}
        & A_h^{-1}C_{0,h}^TS_{0,h}^{-1} \\[1mm]
        S_{0,h}^{-1}C_{0,h}A_h^{-1}
        & -S_{0,h}^{-1}
    \end{bmatrix}.
\end{equation}
Using $\|A_h^{-1}\|_2=O_d(1)$ and
\[
    \|A_h^{-1}C_{0,h}^T\|_2
    \le
    \|A_h^{-1/2}\|_2\|A_h^{-1/2}C_{0,h}^T\|_2
    =
    \|A_h^{-1/2}\|_2\|S_{0,h}\|_2^{1/2}
    =
    O_d(1),
\]
we find that every block of \eqref{eq:K0-inverse} is uniformly bounded. Hence,
$\|\widehat K_{0,h}^{-1}\|_2=O_d(1)$. On the other hand, the lower-right block gives
$\|\widehat K_{0,h}^{-1}\|_2\ge \|S_{0,h}^{-1}\|_2=\Omega_d(1)$. Therefore,
$\|\widehat K_{0,h}^{-1}\|_2=\Theta_d(1)$.

For the uniform Cartesian MAC grid, $\|A_h\|_2=\Theta_d(h^{-2})$ and $\|C_{0,h}\|_2\le\|B_h\|_2=O_d(h^{-1})$. Therefore,
\[
    \Omega_d(h^{-2})
    =
    \|A_h\|_2
    \le
    \|\widehat K_{0,h}\|_2
    \le
    \|A_h\|_2+\|C_{0,h}\|_2
    =
    O_d(h^{-2}).
\]
Hence, $\|\widehat K_{0,h}\|_2=\Theta_d(h^{-2})$. Combining the two bounds gives
\[
    \kappa_2(\widehat K_{0,h})
    =
    \Theta_d(h^{-2}),
\]
which completes the proof.
\end{proof}

Despite its favorable spectral behavior, the transformation introduces the block $Z^TB_h$. For a generic orthonormal basis $Z$, this block is no longer represented directly by the local MAC stencil. Therefore, an efficient quantum implementation would additionally require an explicit efficient realization of $Z$, or of a suitable unitary extension of $Z$. This motivates the rank-one formulation introduced in Section~\ref{sec:quantum-compatible}.

\section{Other Possible State-Preparation Methods}
\label{app:alternative-state-preparation}

Section~\ref{subsec:forcing-state-preparation} prepares the forcing state using reversible value access. When the forcing field has additional structure, other state-preparation methods may also be applicable. For a more comprehensive comparison of quantum state-preparation methods for known functions, we refer to Ref.~\cite{rosenkranz2025multivariate}. In this appendix, we discuss two alternative approaches: QSVT-based state preparation and the Grover--Rudolph method.

Throughout this appendix, $d$ denotes the spatial dimension, $\ell$ denotes a polynomial degree, and $0<\epsilon_b<1$ denotes the target error of the input state, which is distinct from the QLSP solution-state error $\epsilon_x$.

\subsection{QSVT-Based State Preparation}
\label{app:polynomial-state-preparation}

Unlike the black-box construction, QSVT-based state preparation encodes function values into quantum amplitudes through polynomial transformations without requiring reversible function evaluation.

\subsubsection{Univariate Functions}

Following McArdle, Gily\'{e}n, and Berta~\cite{mcardle2025arithmetic}, consider a real-valued function $f$ sampled at $N=2^n$ uniformly spaced points $x_j\in[-a,a)$. The construction first block-encodes the diagonal matrix with entries $\sin(x_j/a)$ using $\mathcal{O}(n)$ gates. A degree-$\ell$ polynomial $P_\ell$ is then applied through QSVT to a uniform superposition, which loads the approximate function values
\[
\widetilde f(x):=P_\ell(\sin(x/a))
\]
into the quantum amplitudes.

We define the sampled filling fraction of a function $f$ as
\begin{equation}
\label{eq:app-filling-fraction}
    \mathcal F_f
    :=
    \frac{\sqrt{\sum_j|f(x_j)|^2}}
         {\sqrt{N}\,\|f\|_\infty}.
\end{equation}
For a function of definite parity, suppose that $P_\ell$ has matching parity, satisfies $|P_\ell(y)|\leq 1$ for $y\in[-1,1]$, and achieves the approximation error
\begin{equation}
\label{eq:app-qsvt-error}
    \left\|
        \widetilde f-\frac{f}{\|f\|_\infty}
    \right\|_\infty
    \leq
    \frac{\epsilon_b}{3}
    \min\{\mathcal F_f,\mathcal F_{\widetilde f}\}.
\end{equation}
According to Theorem~1 of Ref.~\cite{mcardle2025arithmetic}, we can prepare the normalized function state up to trace-distance error $\epsilon_b$ with gate complexity
\begin{equation}
\label{eq:app-qsvt-cost}
    C_b^{\mathrm{QSVT}}
    =
    \mathcal{O}\left(
        \frac{n\ell}{\mathcal F_{\widetilde f}}
    \right).
\end{equation}
Here $\mathcal{O}(n\ell)$ is the cost of the polynomial transformation, while $\mathcal{O}(\mathcal F_{\widetilde f}^{-1})$ comes from amplitude amplification. The construction uses three ancillary qubits for functions of definite parity. For mixed-parity functions, one additional ancillary qubit is used to combine the even and odd components through LCU. Related constructions are discussed in Ref.~\cite{gonzalez2024polynomial}.

\subsubsection{Multivariate Functions}

For a general Stokes forcing field, each component may depend on all $d$ spatial coordinates. Rosenkranz et al.~\cite{rosenkranz2025multivariate} extend polynomial-based state preparation to multivariate functions using tensor-product Fourier or Chebyshev expansions of the form
\begin{equation}
    f_\ell(\bm x)
    =
    \sum_{\bm k}c_{\bm k}
    \prod_{r=1}^{d}\phi_{k_r}(x_r).
\end{equation}
The individual basis operators are combined using LCU and applied to a uniform superposition. The resulting normalized approximate function state has success probability
\begin{equation}
\label{eq:app-lcu-success}
    p_{\mathrm{LCU}}
    =
    \frac{\sum_{\bm j}|f_\ell(\bm x_{\bm j})|^2}
         {2^{dn}\left(\sum_{\bm k}|c_{\bm k}|\right)^2},
\end{equation}
where $n$ is the number of index qubits for each coordinate.

For a maximum expansion degree $\ell$ in each coordinate, the Fourier and Chebyshev constructions have single-shot gate complexities
\begin{align}
\label{eq:app-lcu-costs}
    C_{\mathrm{Fourier}}
    &=
    \mathcal{O}\left(
        (2\ell+1)^d+dn\log(\ell+1)
    \right),\\
    C_{\mathrm{Chebyshev}}
    &=
    \mathcal{O}\left(
        (\ell+1)^d+d\ell n\log(n+1)
    \right).
\end{align}
Amplitude amplification introduces an additional multiplicative factor $\mathcal{O}(p_{\mathrm{LCU}}^{-1/2})$. As in the black-box construction, exact amplification requires access to the corresponding success amplitude.

For the MAC forcing state, these constructions additionally require component selection, face-centered coordinate shifts, and exclusion of the padded indices. Therefore, their overall efficiency depends on the approximation degree, the expansion coefficients, and the success probability.

Multivariable quantum signal processing (M-QSP)~\cite{rossi2022mqsp} provides another possible approach. However, polynomial realizability and phase synthesis remain nontrivial~\cite{mori2024mqspcomment}. We therefore do not assume a general efficient multivariate QSVT construction in the main complexity analysis.

\subsection{Grover--Rudolph State Preparation}
\label{app:grover-rudolph-state-preparation}

Unlike the black-box and polynomial-based constructions, the Grover--Rudolph method~\cite{grover2002integrable} recursively loads a probability distribution into quantum amplitudes. To prepare the forcing state, we apply the method to the squared forcing magnitudes and then restore their signs.

\subsubsection{Quantum Circuit}

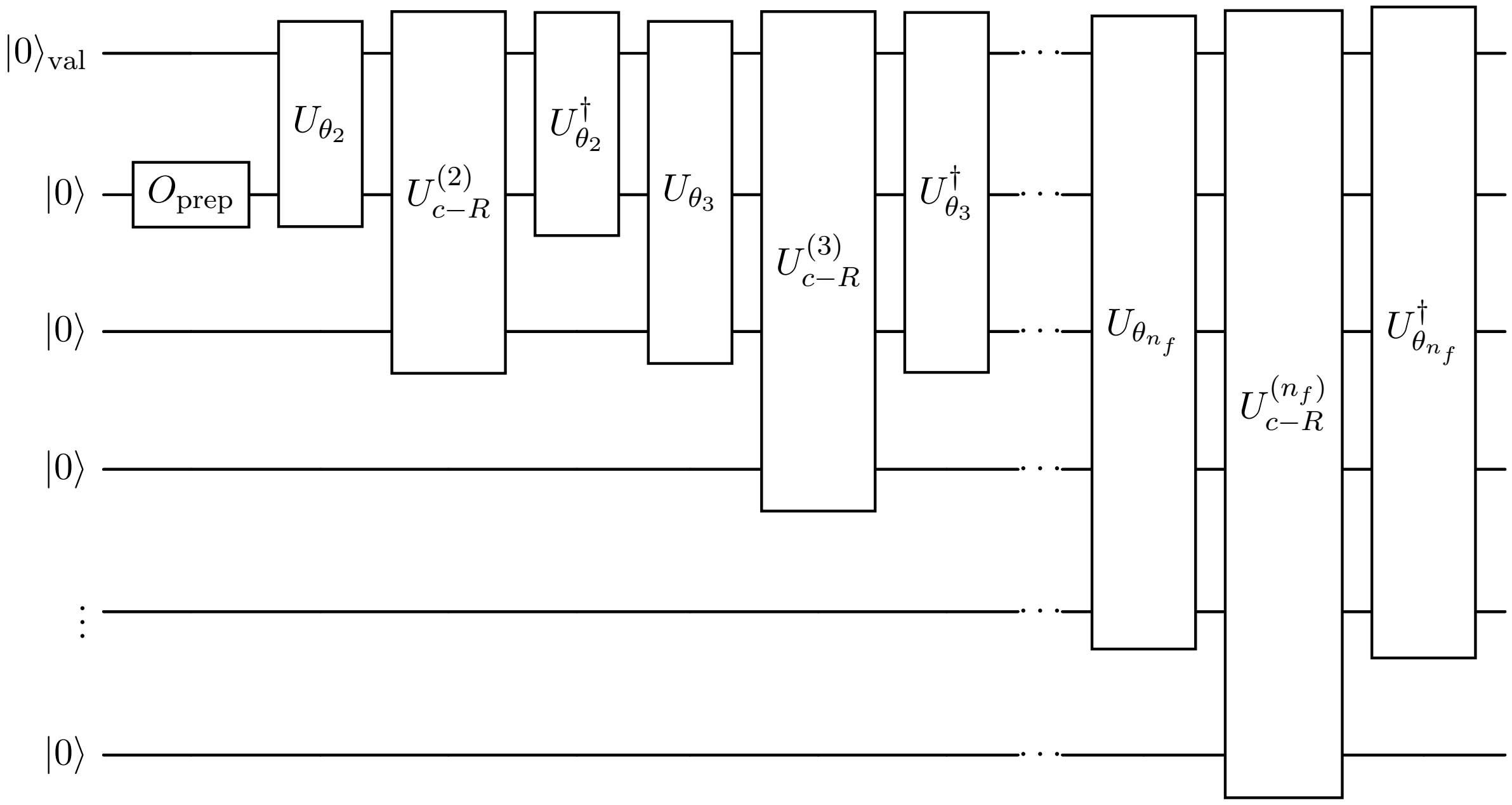
\begin{figure}[t]
\centering
\resizebox{\textwidth}{!}{%
\begin{quantikz}[row sep=0.55cm, column sep=0.3cm]
\lstick{$|0\rangle_{\rm val}$}
& \qw
& \gate[wires=2]{U_{\theta_2}}
& \gate[wires=3]{U_{c-R}^{(2)}}
& \gate[wires=2]{U_{\theta_2}^\dagger}
& \gate[wires=3]{U_{\theta_3}}
& \gate[wires=4]{U_{c-R}^{(3)}}
& \gate[wires=3]{U_{\theta_3}^\dagger}
& \push{\cdots} \qw
& \gate[wires=5]{U_{\theta_{n_f}}}
& \gate[wires=6]{U_{c-R}^{(n_f)}}
& \gate[wires=5]{U_{\theta_{n_f}}^\dagger}
& \qw
\\
\lstick{$|0\rangle$}
& \gate{O_{\mathrm{prep}}}
& \qw & \qw & \qw
& \qw & \qw & \qw
& \push{\cdots} \qw
& \qw & \qw & \qw
& \qw
\\
\lstick{$|0\rangle$}
& \qw
& \qw & \qw & \qw
& \qw & \qw & \qw
& \push{\cdots} \qw
& \qw & \qw & \qw
& \qw
\\
\lstick{$|0\rangle$}
& \qw
& \qw & \qw & \qw
& \qw & \qw & \qw
& \push{\cdots} \qw
& \qw & \qw & \qw
& \qw
\\
\lstick{$\vdots$}
& \qw
& \qw & \qw & \qw
& \qw & \qw & \qw
& \push{\cdots} \qw
& \qw & \qw & \qw
& \qw
\\
\lstick{$|0\rangle$}
& \qw
& \qw & \qw & \qw
& \qw & \qw & \qw
& \push{\cdots} \qw
& \qw & \qw & \qw
& \qw
\end{quantikz}%
}
\caption{Quantum circuit for the Grover--Rudolph state-preparation method.}
\label{fig:grover-rudolph-circuit}
\end{figure}

We encode the component and spatial indices $(s,\bm i)$ into a single binary index $j\in\{0,\ldots,M_f-1\}$, with $F_j=0$ for the padded indices. Define
\[
p_j:=\frac{|F_j|^2}{\|\bm F\|_2^2},
\]
and let $P_z$ denote the total probability mass of all indices whose binary representations begin with the prefix $z$. The recursive state-preparation circuit is shown in Fig.~\ref{fig:grover-rudolph-circuit}.

The circuit uses three types of oracles:
\begin{itemize}
    \item \textbf{Initialization $O_{\mathrm{prep}}$:} prepares the first qubit according to
    \[
    O_{\mathrm{prep}}|0\rangle
    =
    \sqrt{P_0}|0\rangle+\sqrt{P_1}|1\rangle.
    \]

    \item \textbf{Angle oracle $U_{\theta_m}$ ($m=2,\ldots,n_f$):} conditioned on the $(m-1)$-bit prefix $z$, computes the rotation angle into the ancilla register:
    \[
        U_{\theta_m}: |0\rangle_{\rm val}|z\rangle
        \longmapsto
        |\theta_z\rangle_{\rm val}|z\rangle,
        \qquad
        \theta_z:=2\arccos\sqrt{\frac{P_{z0}}{P_z}},
    \]
    where $\theta_z$ can be chosen arbitrarily when $P_z=0$, since the corresponding branch has zero amplitude.

    \item \textbf{Controlled rotation $U_{c-R}^{(m)}$ ($m=2,\ldots,n_f$):} conditioned on $|\theta_z\rangle_{\rm val}$, rotates the $m$-th qubit according to
    \[
        U_{c-R}^{(m)}:
        |\theta_z\rangle_{\rm val}|z\rangle|0\rangle
        \longmapsto
        |\theta_z\rangle_{\rm val}|z\rangle
        \otimes
        \left(
            \cos\frac{\theta_z}{2}|0\rangle
            +
            \sin\frac{\theta_z}{2}|1\rangle
        \right),
    \]
    after which $U_{\theta_m}^\dagger$ uncomputes the ancilla register.
\end{itemize}

Finally, we apply the phase oracle
\[
O_{\mathrm{sign}}|j\rangle
=
(-1)^{\mathbb{I}(F_j<0)}|j\rangle
\]
to restore the signs. The overall unitary is
\begin{equation}
\label{eq:gr-overall-unitary}
    U_{\mathrm{GR}}
    :=
    (I_{\rm val}\otimes O_{\mathrm{sign}})
    \left(U_{\theta_{n_f}}^\dagger U_{c-R}^{(n_f)} U_{\theta_{n_f}}\right)
    \cdots
    \left(U_{\theta_2}^\dagger U_{c-R}^{(2)} U_{\theta_2}\right)
    O_{\mathrm{prep}}.
\end{equation}
It deterministically prepares the target forcing state:
\[
    U_{\mathrm{GR}}
    \bigl(
        |0\rangle_{\rm val}|0\rangle^{\otimes n_f}
    \bigr)
    =
    |0\rangle_{\rm val}|b\rangle.
\]

\subsubsection{State-Preparation Complexity}

Let $T_\theta$ and $T_{c-R}$ be uniform upper bounds on the gate complexities of $U_{\theta_m}$ and $U_{c-R}^{(m)}$ over all levels, and let $T_{\mathrm{sign}}$ denote the gate complexity of $O_{\mathrm{sign}}$. The initialization oracle $O_{\mathrm{prep}}$ is a single-qubit rotation and has $\mathcal{O}(1)$ cost. According to Eq.~\eqref{eq:gr-overall-unitary}, the $n_f-1$ recursive loading steps together with the final sign oracle give the total gate complexity
\begin{equation}
\label{eq:gr-grid-complexity}
    \mathcal{O}\!\left(
        n_f(T_\theta+T_{c-R})
        +
        T_{\mathrm{sign}}
    \right)
    =
    \mathcal{O}\!\left(
        d\log N_x\,
        (T_\theta+T_{c-R})
        +
        T_{\mathrm{sign}}
    \right),
\end{equation}
where we have used $n_f=\mathcal{O}(d\log N_x)$. To achieve total state-preparation error $\epsilon_b$, it suffices to implement each recursive step to operator-norm error $\mathcal{O}(\epsilon_b/n_f)$.

Unlike the black-box construction, the Grover--Rudolph method requires neither postselection nor amplitude amplification. Its efficiency instead depends on whether the conditional probability ratios $P_{z0}/P_z$ can be computed efficiently and coherently.

\end{document}